\pdfoutput=1
\documentclass{article}
\usepackage{xcolor}

\usepackage{microtype}
\usepackage{graphicx}
\usepackage{tikz}
\usetikzlibrary{arrows.meta,positioning,calc}
\definecolor{lblue}{HTML}{DCE6F0}
\usepackage{subfigure}
\usepackage{booktabs}
\usepackage{makecell}
\usepackage{enumitem}

\usepackage{hyperref}

\usepackage[accepted]{preprint}

\papertitlerunning{Understanding and Preventing KV Capacity Driven Metastability in Agentic LLM Serving}

\usepackage[most]{tcolorbox}
\usepackage{xcolor}

\definecolor{takeawayBg}{HTML}{F4F7F6}
\definecolor{takeawayBorder}{HTML}{1A5276}

\newcounter{takeaway}

\newcommand{\takeaway}[1]{%
    \refstepcounter{takeaway}%
    \begin{tcolorbox}[
        colback=takeawayBg,
        colframe=takeawayBorder,
        title={Takeaway \thetakeaway},
        fonttitle=\sffamily\bfseries,
        arc=3mm,
        sharp corners=downhill
    ]
    #1
    \end{tcolorbox}%
}

\newcommand{\parhead}[1]{\vspace{0.1em}\noindent\textbf{#1}}

\begin{document}

\twocolumn[
\papertitle{Understanding and Preventing KV Capacity Driven Metastability in Agentic LLM Serving}

\papersetsymbol{equal}{*}

\begin{paperauthorlist}
\paperauthor{Euijun Chung}{equal,gt}
\paperauthor{Jae Hyung Ju}{equal,gt}
\paperauthor{Junhyeok Park}{gt}
\paperauthor{Moinuddin Qureshi}{gt}
\paperauthor{Hyesoon Kim}{gt}
\end{paperauthorlist}

\paperaffiliation{gt}{Georgia Institute of Technology, Georgia, USA}

\papercorrespondingauthor{Euijun Chung}{euijun@gatech.edu}
\papercorrespondingauthor{Jae Hyung Ju}{jhju@gatech.edu}

\paperkeywords{Agentic AI, LLM serving, Performance characterization}

\vskip 0.3in

\begin{abstract}
Efficiently provisioning GPUs for LLM serving requires understanding how much additional load a server can sustain while meeting service-level objectives (SLOs).
However, serving performance is highly sensitive to even small fluctuations in request load near the capacity limit.
In this paper, we investigate this sensitivity.
For non-agentic serving, we develop an analytical model of decoding performance and show that active key-value (KV) cache demand grows superlinearly with request load.
Consequently, a server can approach its capacity limit even when its GPU memory utilization is low.
For agentic serving, we identify a more severe failure mode: \emph{metastability}.
We find that a temporary arrival burst can push the server to its KV storage capacity limit, triggering a performance collapse as prefix KV eviction forces subsequent calls to recompute their KV.
The performance collapse can remain long after the burst ends due to a positive feedback loop.
To prevent the metastability, we propose \emph{RampMeter}.
RampMeter estimates the expected KV demand for open sessions and controls the admission of new sessions to prevent KV storage capacity from being exhausted.
Evaluations using two production agentic traces show that RampMeter prevents metastable collapse, restoring almost 90\% of calls within their SLOs.

\end{abstract}
]

\printAffiliationsAndNotice{\paperEqualContribution}

\section{Introduction}\label{sec:intro}

As AI agents become more capable, the computational demand for large language model (LLM) serving has surged.
Meeting this growing demand efficiently requires careful provisioning of GPU resources~\cite{stojkovic2025dynamollm}.
Overprovisioning wastes costly resources and energy, whereas underprovisioning causes requests to accumulate queueing delays and violate service-level objectives (SLOs).

\begin{figure*}[t]
    \centering
    \includegraphics[width=\textwidth]{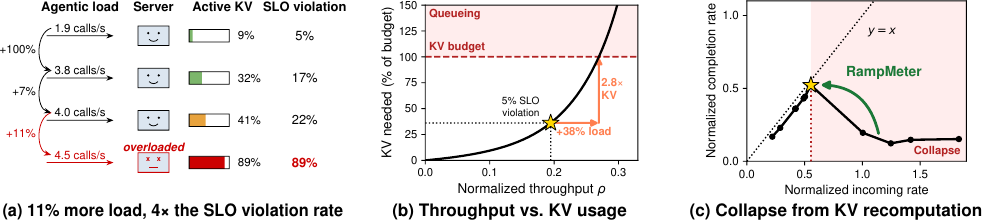}
    \vspace{-0.25in}
    \caption{(a) Near its limit, an 11\% increase in load quadruples SLO violation and overloads the server.
    (b) The KV requirement grows superlinearly with normalized throughput $\rho$ (Qwen3-235B, 8xH200). Star: 5\% SLO violation.
    (c) In agentic serving, the completion rate collapses when incoming rate passes a critical point. RampMeter keeps the load left of this point (FreeInference, Llama-70B, 4xH200).}
    \label{fig:teaser}
\end{figure*}

Determining the appropriate capacity, however, is challenging.
Request arrival rates fluctuate over time, and serving performance can be highly sensitive to small changes in load near the capacity limit~\cite{wang2025burstgpt, xiang2026servegen}.
Figure~\ref{fig:teaser}(a) shows that an 11\% increase in request load quadruples the SLO violation rate.
Although serving systems can scale out to handle increased load, the scale out comes at a cost and cannot be provisioned instantaneously.
Understanding how serving capacity and performance change with load is therefore critical for efficient resource provisioning.
In this paper, we investigate this relationship for both non-agentic and agentic LLM workloads.

First, for non-agentic workloads, we develop an analytical model of LLM decoding performance.
The model shows the demand for active KV cache in GPU memory grows \emph{superlinearly} with the request load.
Consequently, the unused KV cache budget in GPU memory is not a reliable indicator of how much additional load a server can sustain.
Figure~\ref{fig:teaser}(b) illustrates this nonlinear relationship: a 38\% increase in request rate raises the KV requirement by 2.8$\times$, nearly exhausting the available GPU memory.
This result shows that even a server with substantial free GPU memory can be much closer to its capacity limit than it appears.

Second, we show that a more severe failure mode appears for agentic serving: \emph{metastability}.
In non-agentic serving, when the incoming load exceeds the server's sustainable throughput, the completion throughput saturates.
Limited GPU memory caps the batch size, and excess requests accumulate in the queue.
But once the arrival rate falls below the server's sustainable throughput, the backlog can drain, and the server can recover.
In contrast, under agentic workloads, increasing the load beyond a critical point can cause completion throughput to \emph{decrease} rather than plateau.
More importantly, the server can remain in this degraded state even after the arrival rate returns to a previously sustainable level.

We find that this metastability arises from a positive feedback loop between prefix KV cache eviction and recomputation.
Unlike independent LLM requests, agentic sessions consist of multiple calls that reuse previously processed context~\cite{freeinference2026requests, liu2026agentic}.
To avoid redundant computation, serving systems retain KV caches between calls, often in host DRAM~\cite{gao2024cost}.
The KV cache needs to be retained while sessions are idle, but a burst of new sessions can exhaust the available KV storage pool, forcing the eviction of KV cache belonging to idle yet ongoing sessions.
When these sessions resume, the evicted KV must be recomputed, consuming GPU resources, increasing call latency, and increasing session lifetime.
The longer session lifetime leaves more unfinished sessions competing for the limited KV storage capacity, triggering even more eviction and recomputation.
Figure~\ref{fig:teaser} (c) illustrates the resulting loss of serving capacity: prefix recomputation causes the completion rate to fall far below the incoming rate.
Even after the burst subsides, the positive feedback loop can leave the server in a \textit{metastable} degraded state that persists even after arrival rates return to a previously sustainable level~\cite{huang2022metastable,bronson2021metastable}.

Finally, to prevent metastability, we propose \textit{RampMeter}.
RampMeter estimates the KV cache demand of open agentic sessions and controls the admission of new sessions.
New sessions are delayed when their admission is predicted to push the KV storage demand beyond the available capacity.
Inspired by freeway traffic control~\cite{papageorgiou2002freeway}, the admission policy protects the cached prefix KV of ongoing sessions and prevents the feedback loop of eviction and recomputation.
Our evaluation using two production agentic traces shows RampMeter successfully prevents metastability after a burst.
In a real system experiment, it restores time-to-first-token (TTFT) SLO attainment to approximately 90\% following a burst.

Overall, this paper makes the following contributions:
\vspace{-1.0em}
\begin{itemize}[leftmargin=*]
\item We model the capacity-throughput relationship in LLM decode and show that sustaining higher throughput requires \textit{superlinearly} more active KV capacity.
\vspace{-0.5em}
\item We identify and characterize \emph{metastability} in agentic LLM serving, showing how a request burst can trigger a positive feedback loop of KV eviction and recomputation.
\vspace{-0.5em}
\item We develop \textit{RampMeter}, which prevents metastable collapse by controlling the admission of new sessions.
\vspace{-0.5em}
\end{itemize}

\section{Background and Motivation}\label{sec:background}

\subsection{Prefill, Decode, and Continuous Batching}\label{sec:bg-batching}

LLM inference consists of prefill, which processes input tokens and constructs the KV cache, and decode, which generates tokens autoregressively from that cache.
Prefill is typically compute-bound, while decode is memory bandwidth-bound.
Continuous batching allows requests to join and leave a running batch dynamically~\cite{yu2022orca}.
Larger batches improve throughput by amortizing weight accesses, but increase the amount of KV cache that is read per decode step, increasing time between tokens (TBT).

\subsection{KV Capacity and Memory Pressure}\label{sec:bg-kv}

\begin{figure}[b]
    \centering
    \includegraphics[width=0.5\textwidth]{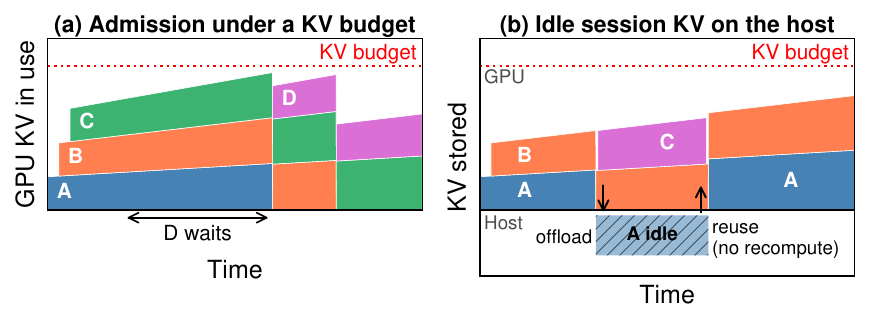}
    \vspace{-0.4in}
    \caption{(a) Requests share the GPU KV budget, and a new request (D) waits for admission until running requests free enough KV. (b) While an agentic session (A) waits on a tool, its KV moves to host memory and frees GPU KV for other requests; its next call reuses this KV without recomputation.}
    \label{fig:background}
\end{figure}

GPU memory is shared among model weights, execution state, and KV cache.
The memory left for KV cache sets the KV budget.
The size of KV cache grows with the number of active requests and their sequence lengths.
When the budget is almost full, the server queues new requests until running requests complete and free enough space (Figure~\ref{fig:background}(a)).

\subsection{Agentic Turns and KV Retention}\label{sec:bg-agentic}

Agentic workloads consist of sessions.
A session is primarily a sequence of LLM requests, or calls, separated by user interactions and tool execution.
The KV cache for a session grows across turns as the session history accumulates.
Between calls, the session and its KV cache are idle.
Because each call's prompt repeats most of the previous one, the server stores this idle KV cache to reuse it in the next call.

Retaining idle KV cache in GPU memory consumes capacity that could serve active requests.
To retain more idle KV cache beyond GPU memory capacity, serving systems often store it in host memory~\cite{gao2024cost}.
When this KV storage is full, an eviction policy, typically least recently used (LRU)~\cite{pan2026kvflow}, discards some idle KV cache to make room for newer KV.
If a session returns after its KV cache was evicted, the server must recompute that KV cache.
The recomputation is costly, incurring longer latency~\cite{gao2024cost}, especially with the longer context length of agentic serving.

\section{Experimental Methodology}\label{sec:method}

To study how KV capacity affects LLM decoding, we combine analytical modeling, measurements from an 8$\times$H200 node, and simulation calibrated to these measurements.

\parhead{System configuration.}
We use kernel measurements collected on an 8$\times$H200 node with vLLM~0.24.0~\cite{kwon2023efficient} for Llama 3.1-70B, Qwen3-30B-A3B, and Qwen3-235B-A22B in BF16.
The measurements cover TP degrees of 1, 2, 4, and 8 and a range of batch sizes and input and context lengths for both prefill and decode.
Unless stated otherwise, prefill and decode share each GPU with chunked prefill (vLLM default, 8192 tokens per step).

\parhead{Metrics.}
We measure latency using time to first token (TTFT), including queueing and prefill, and TBT, averaged over each request's output tokens.
Throughput counts completed requests per unit time, while goodput counts only requests meeting the SLOs.
We set each SLO to five times the corresponding unloaded latency measured with a single request~\cite{stojkovic2025dynamollm}.
Requests violating either SLO or unfinished at the end of the measurement window count as violations.
We define $\lambda_{\mathrm{SLO}}$ as the maximum mean arrival rate at which fewer than 5\% of requests violate the SLO.

\parhead{Simulation.}
We use AISimulate~\cite{aisimulate}, which composes each engine step from measured kernel times (GEMM, attention, MoE, and communication) and simulates request arrivals, continuous batching, KV allocation, admission waiting, and preemption.
Since the simulator does not model all framework overheads, we focus on relative performance changes rather than absolute latencies.

\parhead{Workloads.}
We evaluate both single-turn requests and agentic multi-turn workloads with tool calls.
For single-turn we first use synthetic workloads with varying arrival rates, arrival variability, and input and output lengths.
We write request lengths as $X$/$Y$ for $X$ input tokens and exponentially distributed output lengths with a mean of $Y$ tokens.

For agentic workloads we replay two production agentic traces, FreeInference~\cite{freeinference2026requests} and Azure Copilot~\cite{liu2026agentic}, summarized in Table~\ref{tab:traces}.
Both traces exhibit long input contexts (53K--167K median tokens) but relatively few new input tokens per call (670--721), resulting in high prefix reuse (95--98\%).
As a conversational contrast, we replay Chutes~\cite{chutes2025metadata}.
Each Chutes request is a single call with no prefix shared across requests; its input is 2.1K tokens (12K at the 90th percentile) and its output 274 tokens (728).

To control the load we sample sessions at random from each agentic trace and start them as a Poisson process at a chosen rate.
Each later call of a session arrives its recorded gap after the previous call completes, so slower calls delay the rest of their session.
Prefix reuse depends on KV availability: cached prefixes are reused if retained in GPU memory or, when offloading is enabled, host memory; otherwise, they are recomputed.
We also track KV occupancy, backlog, preemptions, and recomputation work.

\begin{table}[t]
\centering
\vspace{-0.1in}
\caption{Agentic traces: FreeInference (one weekday) and Azure Copilot (seven days, one model). Per-call and per-session statistics are medians, with the 90th percentile in parentheses.
}
\label{tab:traces}
\small
\begin{tabular}{@{}lcc@{}}
\toprule
 & FreeInference & \makecell{Azure\\Copilot} \\
\midrule
Sessions & 259 & 22,492 \\
LLM calls / session & 39 (259) & 16 (78) \\
Tool-driven calls / session & 35 (235) & 13 (71) \\
Session duration (min) & 28 (553) & 9.2 (194) \\
Input tokens / call & 167K (418K) & 53K (134K) \\
New input tokens / call & 670 (2.9K) & 721 (3.9K) \\
Output tokens / call & 301 (1.3K) & 149 (715) \\
Gap between calls (s) & 2.1 (38) & 1.5 (55) \\
Prefix reuse (\% of input) & 98 & 95 \\
\bottomrule
\end{tabular}
\end{table}

\section{Modeling Decode Dynamics}\label{sec:decode}

We show that the KV capacity needed to sustain decode throughput grows \textit{superlinearly} with load, and trace how this relationship shapes serving behavior.
We start from an analytical model with constant arrivals and fixed request lengths (Sec.~\ref{sec:throughput-capacity}).
We next add variability to arrival times (Sec.~\ref{sec:arrival-variability}) and identify the operating points that meet latency SLOs (Sec.~\ref{sec:operating-point}). Table~\ref{tab:notation} summarizes the notation.

\begin{table}[h]
    \centering
    \caption{Key notation of terms used throughout the paper.}
    \label{tab:notation}
    \small
    \begin{tabular}{@{}ll@{}}
    \toprule
    \textbf{Symbol} & \textbf{Description} \\
    \midrule
    $B$ & Decode batch size \\
    $L_{in}, L_{out}$ & Average input and output length of the request \\
    $\alpha, \beta$ & Fixed and per-request step time \\
    $\rho$ & Normalized throughput \\
    $\rho_{\mathrm{cap}}$ & $\rho$ at which KV fills the budget \\
    $\lambda_{\mathrm{SLO}}$ & Largest arrival rate meeting the SLO \\
    \bottomrule
    \end{tabular}
\end{table}

\subsection{Throughput--Capacity Relationship}\label{sec:throughput-capacity}
To serve more requests per second, a server must increase its batch size, and every request in the batch keeps its KV in memory.
A larger batch also makes each decode step slower, as more KV must be read from HBM, which keeps requests in the batch longer.
We model TBT, the duration of one decode step, as a function of the batch size $B$,
\vspace{-0.05in}
$$
\mathrm{TBT}(B)=\alpha+\beta B+f(B).
\vspace{-0.05in}
$$
Here, $\alpha$ is the \textit{fixed cost} of each step, such as weight reads or network delay, and $\beta$ is the \textit{cost each additional request adds}, mainly reading its KV cache from the HBM. $f(B)$ is the cost of activating more experts as an MoE batch grows; it saturates at large batches and is zero for dense models. We present the dense case here and the MoE case in Appendix~\ref{app:model}. We fit these terms to decode step times measured on H200, separately for each model, TP degree, and context length. Each step time is the sum of op-level vLLM 0.24.0 kernel measurements.

\begin{figure}[t]
    \centering
    \includegraphics[width=0.5\textwidth]{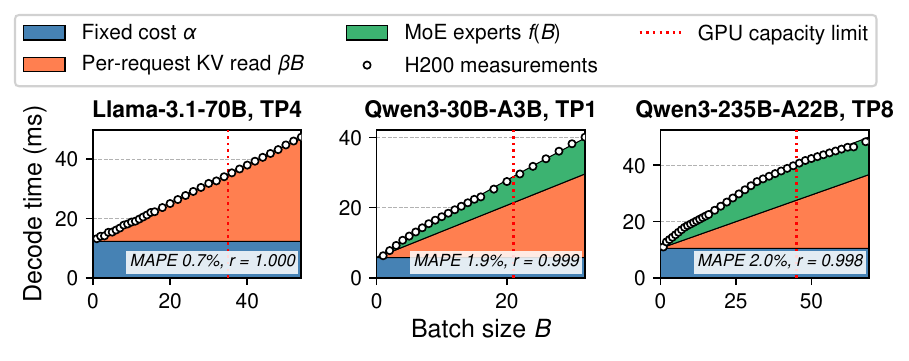}
    \vspace{-0.35in}
    \caption{Decode step time versus batch size at a 32K context on H200: fitted
    $\alpha$, $\beta B$, and $f(B)$ (bands) and op-level kernel measurements (points).
    Red dotted lines mark the KV capacity limit, the largest batch whose KV fits in HBM.}
    \label{fig:decode-breakdown}
\end{figure}

Figure~\ref{fig:decode-breakdown} shows that our analytical model matches measured step times at a 32K context, within 0.7--2.0\% MAPE for all three models. For the dense Llama-3.1-70B, TBT grows linearly with $B$ above $\alpha$. For the MoE models, $f(B)$ adds a rise on top of the linear term, which flattens at large batches for Qwen3-235B.

We now use this model to find the KV a given load requires. The server produces $B/\mathrm{TBT}(B)$ tokens per second, and dividing by the output length $L_{\mathrm{out}}$ gives the number of requests it completes per second. With requests arriving at rate $\lambda$, the server keeps up when $B/(L_{\mathrm{out}}\mathrm{TBT}(B))=\lambda$. Solving for $B$ and multiplying by the KV footprint $k$ of an active request gives the KV capacity a dense model needs,

$$
C(\lambda)=\frac{k\alpha L_{\mathrm{out}}\lambda}{1-\beta L_{\mathrm{out}}\lambda}=\frac{k\alpha}{\beta}\cdot\frac{\rho}{1-\rho}.
$$

Here, we define $\rho=\beta L_{\mathrm{out}}\lambda$ as the \textit{normalized throughput}.
Intuitively, $\rho$ is the share of the server's time spent on per-request work, the KV each running request reads at every step, while the rest of the step is the fixed cost $\alpha$.
At equilibrium, $\rho=\beta B/\mathrm{TBT}(B)$, so a server can measure $\rho$ from its own step times over a recent window, without knowing arrival rates or output lengths.
$\rho$ lies between 0 and 1, and as it approaches 1, the required KV capacity $C$ grows without bound.
$\rho$ therefore shows how close a server is to its limit, which KV occupancy does not.
Appendix~\ref{app:model} gives the derivation and the MoE case.

\begin{figure}[t]
    \centering
    \includegraphics[width=0.5\textwidth]{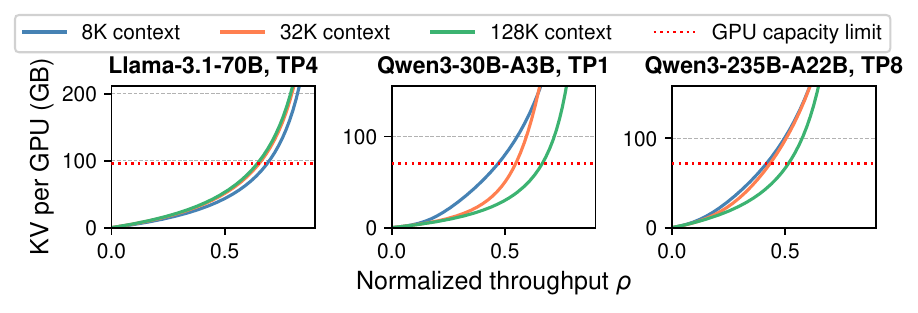}
    \vspace{-0.35in}
    \caption{KV capacity per GPU required to sustain a normalized throughput $\rho$
    at 8K, 32K, and 128K contexts on H200. Red dotted lines mark the KV capacity available
    on each GPU.}
    \label{fig:kv-vs-throughput}
\end{figure}

Figure~\ref{fig:kv-vs-throughput} plots this required KV per GPU against $\rho$ at 8K, 32K, and 128K contexts. The required KV grows slowly at low $\rho$ but rises sharply as $\rho$ approaches 1, so sustaining higher throughput needs a \textit{superlinear} increase in KV capacity. The slope of this curve grows as $1/(1-\rho)^2$, so the same increase in load needs far more KV on a busy server than on a lightly loaded one (Appendix~\ref{app:model}). As a result, a GPU runs out of KV well before its decode throughput peaks. At a 32K context, Llama-3.1-70B reaches $\rho\approx0.65$ and the Qwen3 models only 0.43--0.55.

\takeaway{KV capacity needed to sustain a request throughput grows \textit{superlinearly}, so a server that looks lightly loaded by KV occupancy can fill its KV with a small increase in load.}

\subsection{Arrival Variability, Bursts, and Recovery}\label{sec:arrival-variability}

Unlike constant-rate load, bursty arrivals in real workloads raise KV pressure even when the mean load is unchanged. In the setting of Section~\ref{sec:throughput-capacity}, Poisson arrivals raise the 95th-percentile KV usage by 35--74\% over periodic arrivals at 8K tokens. A burst also leaves extra requests that the server must clear after the arrival rate returns to normal. How fast it clears them depends on whether the burst fits in the server's KV headroom. We show that the $\rho$ model predicts this recovery time in both cases.

\begin{figure}[t]
    \centering
    \includegraphics[width=0.5\textwidth]{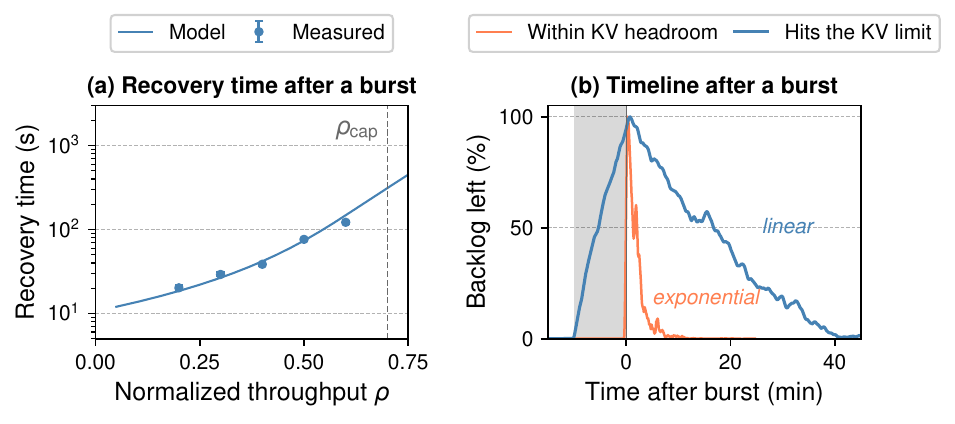}
    \vspace{-0.3in}
    \caption{Recovery after a burst (Qwen3-30B-A3B, 32K/2K tokens). (a) Recovery time versus $\rho$ after short bursts within the KV headroom. (b) Backlog left after a burst. A burst within the KV headroom clears exponentially, and a 10-minute burst (shaded) that hits the KV limit clears linearly.}
    \label{fig:burst-recovery}
\end{figure}

\parhead{Recovery with KV headroom.}
When a burst fits in the KV headroom, the excess decays \textit{exponentially}. A burst leaves extra requests in the batch, and a larger batch completes requests faster, so the excess shrinks by a fixed fraction over time. Analyzing small perturbations around the equilibrium of a dense model gives the time constant $\tau$ of this decay (Appendix~\ref{app:recovery}). Measured in units of $T^{*}=L_{\mathrm{out}}\,\mathrm{TBT}^{*}$, the time to serve one request at equilibrium,
$$
\frac{\tau}{T^{*}}
=\frac{1}{1-\rho}.
$$
Recovery thus takes approximately one request lifetime under light load but grows without bound as $\rho$ approaches 1.
Figure~\ref{fig:burst-recovery}(a) compares the model with measured recovery times on Qwen3-30B-A3B (32K/2K tokens).
Since chunked prefill shares GPU resources with decode, we extend the model to account for MoE execution costs and the decode capacity consumed by prefill, including prefill time in $\rho$.
For $\rho \le 0.5$, predicted recovery times are within 10\% of the measurements.
At $\rho = 0.6$, the measured recovery time is about 18\% shorter than predicted.
In contrast, prefill behaves like a conventional queue with a fixed service rate.
For a given prompt length, the amount of work per request is independent of the queue length.
After a burst, the backlog drains at a constant rate determined by the spare capacity.

\parhead{Recovery without KV headroom.}
When a burst fills the KV pool, the excess drains \textit{linearly} and much more slowly.
With unlimited KV capacity, a larger batch completes requests faster.
However, near saturation, each added request slows every decode step, so it completes only slightly more requests than arrive.
At full KV capacity, the batch cannot grow at all, so the server completes requests at a fixed rate set by $\rho_{\mathrm{cap}}$, the normalized throughput at which KV demand fills the budget, and the excess shrinks by the same amount every second.
Recovery then takes time in proportion to the burst size and to $1/(\rho_{\mathrm{cap}}-\rho)$, so it grows without bound as the load approaches $\rho_{\mathrm{cap}}$ rather than 1.
Figure~\ref{fig:burst-recovery}(b) shows this on Qwen3-30B-A3B (32K/2K tokens) at $0.9\rho_{\mathrm{cap}}$.
A short burst that stays within the headroom recovers the same way with or without a KV budget.
A 10-minute burst that doubles the arrival rate fills KV and drains along a straight line, as the model predicts.
Across the settings, such a burst takes 1.4--3.6$\times$ as long to clear as with unlimited KV.

\takeaway{A burst that stays within the KV headroom clears \textit{exponentially}, but one that fills KV clears \textit{linearly}.}

\subsection{SLO-Compliant Operating Point}\label{sec:operating-point}

Bursts and slow recovery set how much headroom a server needs to meet its latency SLO.
We define $\lambda_{\mathrm{SLO}}$ as the \textit{largest arrival rate when less than 5\% of requests violate the SLO}, and measure the KV occupancy at the SLO-compliant operating point.
We run Llama-3.1-70B and the Qwen3 models with 32K/2K tokens under Poisson, gamma and lognormal (CV 2), and recurring-burst arrivals that double the rate for 5 of every 30 minutes, all at the same mean rate.

\begin{figure}[t]
    \centering
    \includegraphics[width=0.5\textwidth]{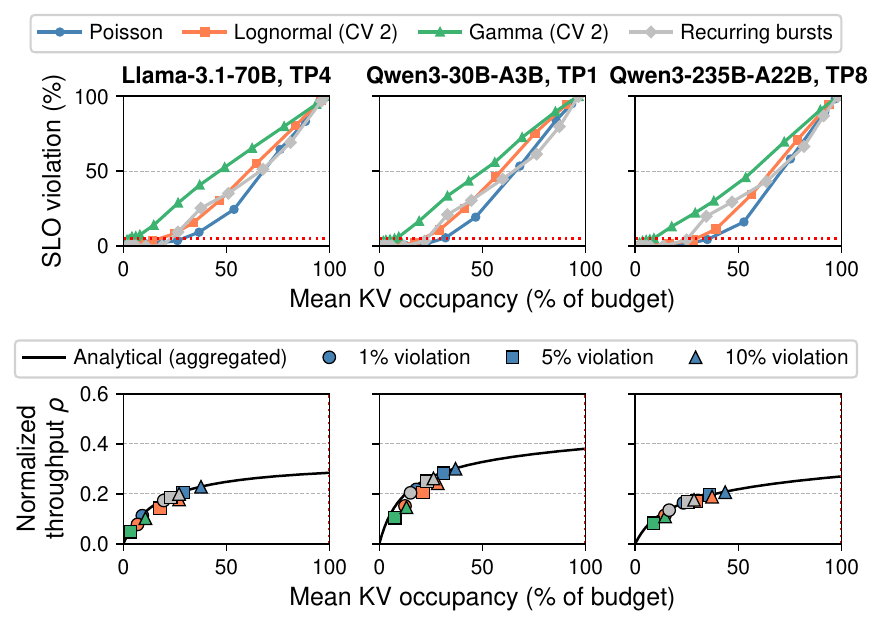}
    \vspace{-0.35in}
    \caption{SLO-compliant operating point under four arrival patterns. Top: SLO violation versus mean KV occupancy. Bottom: normalized throughput versus mean KV occupancy, with measured points at 1\%, 5\%, and 10\% SLO violation.}
    \label{fig:operating-point}
\end{figure}

\parhead{Required KV headroom.}
Figure~\ref{fig:operating-point} shows that a server must run far below its KV budget to meet the SLO, and that burstier arrivals push it lower still. With Poisson arrivals, the SLO breaks at a mean KV occupancy of only 29--36\%. At 32K-token inputs, only 20--45 requests fit in KV, so small fluctuations in arrivals cause large swings in KV demand. Burstier arrivals lower the SLO-compliant occupancy further, to 23--25\% under recurring bursts and 3--9\% under gamma arrivals. Recurring bursts exceed the service capacity for minutes at a time, and requests that arrive before the backlog drains miss the SLO.

\parhead{Request lengths and Multiple nodes.} Appendix~\ref{app:request-lengths} varies the mean input and output lengths. They change the sustainable throughput by up to 14$\times$, but the TTFT SLO still breaks at 0.86--0.97 of $\rho_{\mathrm{cap}}$, while the KV occupancy ranges from 55\% to 79\%.
Appendix~\ref{app:scaleout} shows that adding nodes lowers the headroom each node needs when bursts at different nodes do not line up.

\takeaway{A server must keep its mean KV occupancy far below the budget to meet the SLO, and burstier arrivals push it lower still.}

\section{The Cost of KV Retention in Agentic Serving}\label{sec:agentic}

In this section, we study how KV retention across calls changes overload behavior in agentic serving.
Overload can evict retained prefixes, forcing later calls to recompute them and increasing the work needed to serve each call.

\begin{figure}[t]
\centering
\includegraphics[width=0.5\textwidth]{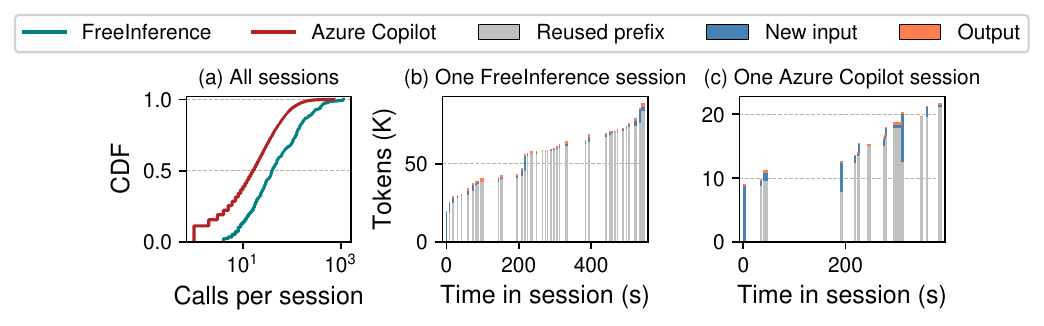}
\vspace{-0.3in}
\caption{Agentic traces. (a) Calls per session. (b, c) One session from each trace: each bar is a call from its start to its end, split into reused prefix, new input, and output; gaps are tool and user time.}
\label{fig:trace-shape}
\end{figure}

\subsection{What Changes with Agentic Traces}\label{sec:agentic-turns}\label{sec:kv-retention}

\begin{figure}[t]
\centering
\includegraphics[width=0.5\textwidth]{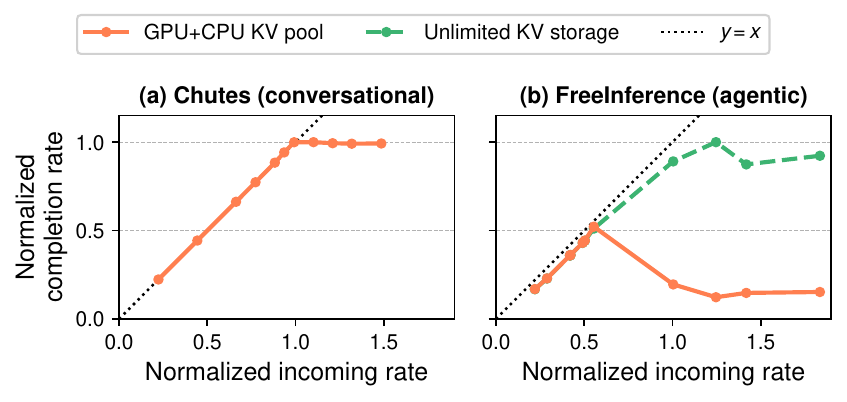}
\vspace{-0.3in}
\caption{Completion rate versus incoming rate at a steady load. (a) In non-agentic serving, the completion rate saturates under overload. (b) In agentic serving, it collapses beyond a critical load.}
\label{fig:steady-collapse}
\end{figure}

\parhead{More load, less output.} In agentic serving, more load can make each call more expensive, because evicted prefixes must be recomputed. Figure~\ref{fig:steady-collapse} compares a conversational trace with an agentic one at a steady load, without any burst.
With Chutes~\cite{chutes2025metadata}, whose requests share no prefixes in our replay, the completion rate follows the incoming rate until the maximum serving capacity, then plateaus.
The agentic FreeInference trace follows $y=x$ only up to 0.55 of its service rate. Past this knee, its completion rate falls to 0.12--0.20. With unlimited KV storage, the same sessions level off at 0.87--1.00 instead.

We replay each trace on one Llama-3.1-70B replica with a 211.5\,GB host DRAM tier per GPU. Each run holds the session start rate fixed, and runs at higher rates add sessions to those of lower rates. Both axes are normalized to the largest completion rate that the same sessions reach without KV storage limits.

The agentic trace depends on prefix reuse: each call extends the context of the previous one, so most of its input has already been processed (Figure~\ref{fig:trace-shape}).
As more sessions compete for the same KV pool, prefixes remain cached for less time and are increasingly evicted before their next calls.
Past the critical point in Figure~\ref{fig:steady-collapse}(b), recomputing these prefixes consumes most of the server's processing time, causing the completion rate to fall despite the increased load.
KV storage thus limits the throughput the server can sustain by preserving the prefix reuse on which its serving efficiency depends.

\parhead{After a burst.} Agentic load is bursty by nature. Calls return after tool and user gaps that vary widely, so the calls of open sessions bunch up even when sessions start steadily. In Azure Copilot, new sessions arrive like a Poisson process, but the number of calls per minute varies 4.9$\times$ as much as a Poisson process with the same mean, and 4.2$\times$ in FreeInference. A burst can therefore push a server past the knee for a while.

\begin{figure}[t]
\centering
\includegraphics[width=0.5\textwidth]{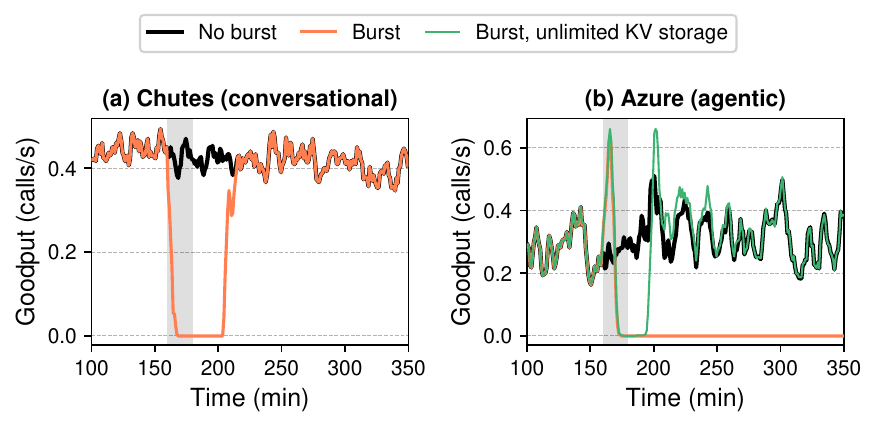}
\vspace{-0.3in}
\caption{Goodput after admitting a burst of requests (shaded). (a) Conversational trace recovers once the backlog drains. (b) Agentic trace stays collapsed due to evictions from KV storage.}
\label{fig:burst-contrast}
\end{figure}

Figure~\ref{fig:burst-contrast} tests whether the server recovers after a temporary arrival burst.
Each run starts from a steady state at a baseline rate $r_0=0.82\lambda_{\mathrm{SLO}}$, where the server meets the SLO.
A burst then raises the arrival rate tenfold on Chutes and adds new sessions at 10$\lambda_{\mathrm{SLO}}$ for 20 minutes on Azure Copilot, after which the rate returns to $r_0$.
Goodput counts calls whose TTFT is within 5$\times$ its unloaded value, capped at 20\,s, in 5-minute windows.
Chutes recovers 13--30 minutes after the burst, although the burst fills the GPU KV and queues thousands of requests.
Without prefix reuse, the server has no cached prefixes to lose, so the backlog drains at the spare service rate.
Azure Copilot instead stays collapsed long after the burst ends.
With unlimited KV storage, where no prefix is ever evicted, it recovers about 20 minutes after the burst, once the excess calls drain.

\subsection{Metastability after Bursts}
\label{sec:agentic-metastability}

\begin{figure}[t]
\centering
\scalebox{0.7}{%
\begin{tikzpicture}[
  x=1mm, y=1mm, font=\sffamily,
  box/.style={draw=black, line width=0.5pt, fill=lblue,
              minimum height=8mm, inner sep=1.2mm,
              align=center, font=\sffamily\small},
  arr/.style={-{Stealth[length=1.6mm,width=1.2mm]}, line width=0.5pt},
]
\node[box, minimum width=48mm] (ws)   at (0,22)  {More active sessions share the KV pool};
\node[box, text width=40mm, minimum height=12mm]    (lru)  at (22,5){Prefixes are evicted\\before their sessions return};
\node[box, text width=30mm, minimum height=12mm]    (rec)  at (22,-12) {Returning sessions\\recompute prefixes};
\node[box, text width=30mm, minimum height=12mm]    (slow) at (-22,-12) {Per-call latency\\increases};
\node[box, text width=30mm, minimum height=12mm]    (open) at (-22,5) {Sessions stay\\open longer};
\node[font=\sffamily\footnotesize\bfseries\itshape, text=red!80!black] (burst) at (0,34) {Burst of new sessions};
\node[font=\sffamily\footnotesize\bfseries\itshape, text=red!80!black, anchor=north]
  at ([yshift=-1mm]rec.south) {prefill load rises};
\draw[arr, red!80!black] (burst.south) -- (ws.north);
\draw[arr] (ws.south -| lru.north) -- (lru.north);
\draw[arr] (lru.south) -- (rec.north);
\draw[arr] (rec.west) -- (slow.east);
\draw[arr] (slow.north) -- (open.south);
\draw[arr] (open.north) -- (ws.south -| open.north);
\end{tikzpicture}}
\vspace{-0.15in}
\caption{The feedback loop keeps the server collapsed after a burst.}
\label{fig:metastable-loop}
\end{figure}
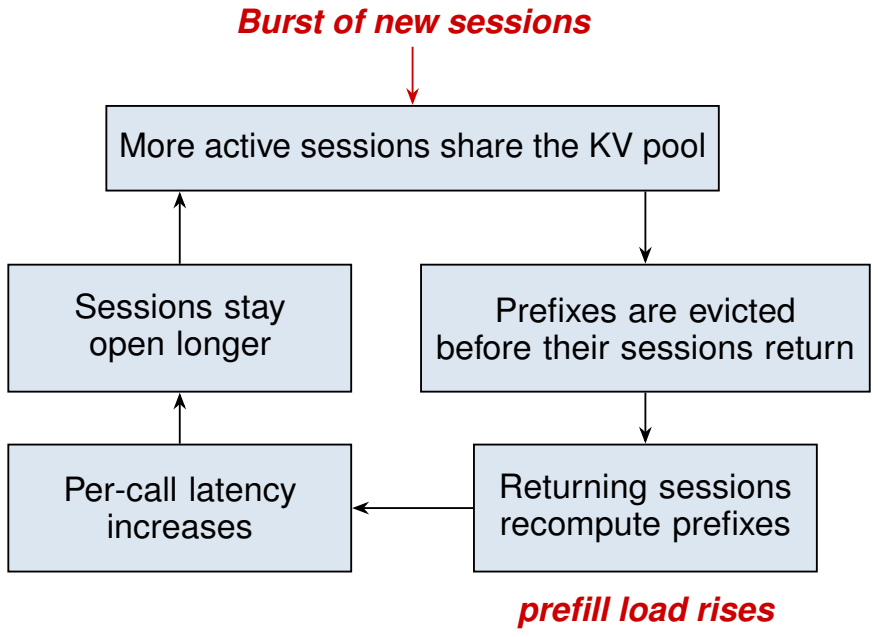

A large burst of new sessions can leave an agentic server in a \textit{metastable} degraded state.
In this state, the server fails to recover even after the arrival rate returns to normal.
The initial overload triggers a feedback loop that generates additional work, keeping the server overloaded after the trigger is gone~\cite{bronson2021metastable,huang2022metastable}.
In agentic serving, this loop can arise when the KV that sessions will soon reuse no longer fits in the GPU+CPU KV pool.
Prefix eviction then forces recomputation, delaying session completion and sustaining KV pressure.

\begin{figure}[t]
\centering
\includegraphics[width=0.5\textwidth]{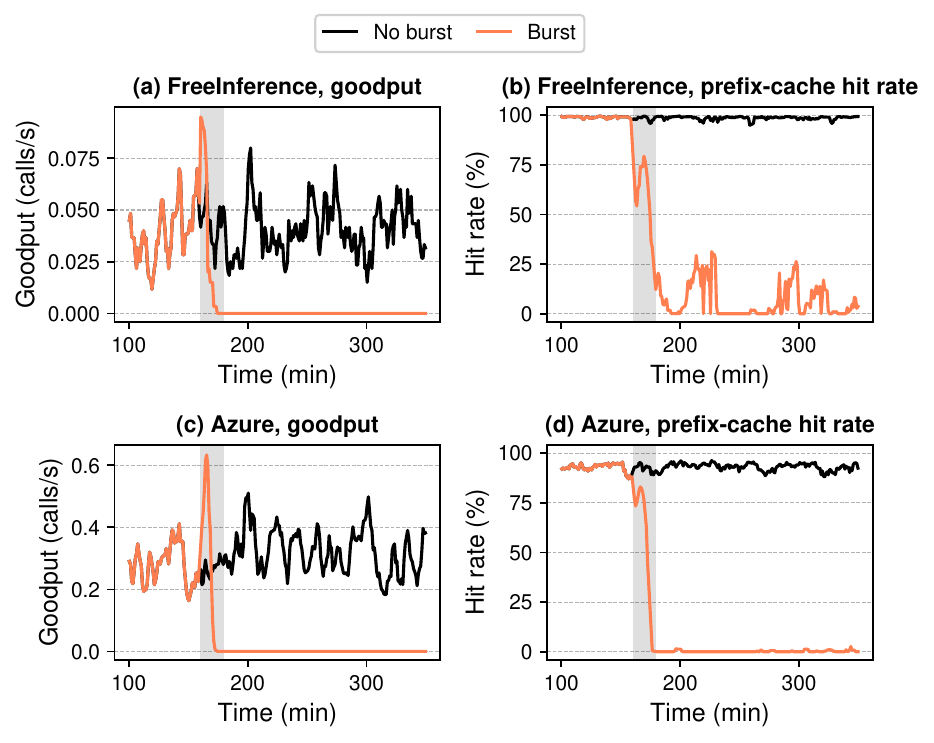}
\vspace{-0.3in}
\caption{Goodput and prefix-cache hit rate after a burst of new sessions: (a, b) FreeInference and (c, d) Azure Copilot. The burst is shaded.}
\label{fig:agentic-burst}
\end{figure}

Figure~\ref{fig:agentic-burst} shows that the collapse holds for both agentic traces.
We use the burst setup of Section~\ref{sec:agentic-turns}.
On FreeInference, the burst raises the total offered load to $\rho=2.0$ for 20 minutes.
We compare each run with the same sessions without the burst and report medians over 4 (Azure Copilot) and 14 (FreeInference) seeds.
After the burst, goodput drops to zero and stays there.
At the same load $r_0$, the server meets the SLO before the burst and stays collapsed after it, so the load alone does not decide its state.

\begin{figure}[t]
\centering
\includegraphics[width=0.5\textwidth]{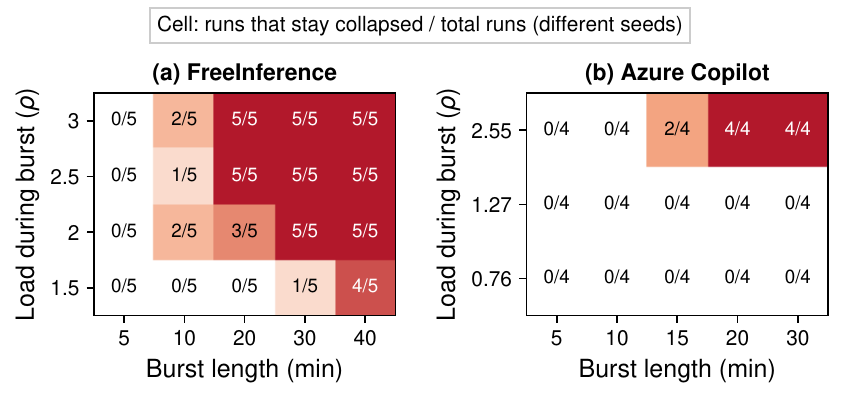}
\vspace{-0.3in}
\caption{Persistent collapse by burst intensity and duration. Each cell shows collapsed runs out of total runs across random seeds.}
\label{fig:trigger-map}
\end{figure}

Whether a burst triggers the collapse depends on both its size and its length (Figure~\ref{fig:trigger-map}).
On FreeInference, no 5-minute burst collapses the server, even at a total load of $\rho=3$, while every burst of 30 minutes or longer at $\rho\ge2$ does.
On Azure Copilot, bursts of up to $\rho=1.27$ never collapse the server, and a burst at $\rho=2.55$, the 10$\lambda_{\mathrm{SLO}}$ burst of Section~\ref{sec:agentic-turns}, collapses half of the runs at 15 minutes and every run beyond.
The server can absorb short bursts, but longer bursts can push the KV demand for open sessions beyond the pool's capacity before the backlog clears, triggering collapse.

\parhead{Eviction of reusable prefixes.} The collapse originates in the eviction of prefixes that their sessions will reuse.
After the burst, the prefix-cache hit rate drops from about 90\% to near zero and does not recover (Figure~\ref{fig:agentic-burst}(b, d)).
Figure~\ref{fig:metastable-loop} summarizes the underlying feedback loop.
Appendix~\ref{app:loop} shows how the prefix hit rate falls as KV demand rises and how longer calls keep more sessions open.
Since the KV pool cannot hold the prefixes of all open sessions, KV eviction typically retains the most recently used ones.
A burst increases both the number of sessions competing for this capacity and the admission delay, shortening prefix lifetimes until prefixes are evicted while their returning calls await admission.
These calls must recompute their prefixes, which inflates prefill work and lengthens every call.
Longer calls, in turn, keep sessions open longer, sustaining contention and the low hit rate. Recomputation then dominates the server's work.
At a steady load past the knee of Figure~\ref{fig:steady-collapse}, recomputed prefixes make up 87--92\% of the tokens the GPU prefills and take an estimated 67--77\% of its busy time.
Each call thus takes 3--4$\times$ the GPU time it would take with its prefix cached, so even the baseline load leaves no spare capacity to drain the backlog, and the loop sustains itself.
Preemption does not contribute to this loop, as the server preempts only 4--27 requests per run.

\takeaway{\textit{Metastability in agentic serving.} Temporary overload can trigger a persistent performance collapse in agentic serving, as KV eviction and recomputation reinforce each other even after the burst ends.}

\subsection{Estimating the Collapse with KV Pressure Model}\label{sec:agentic-predict}

\begin{figure}[t]
\centering
\includegraphics[width=0.45\textwidth]{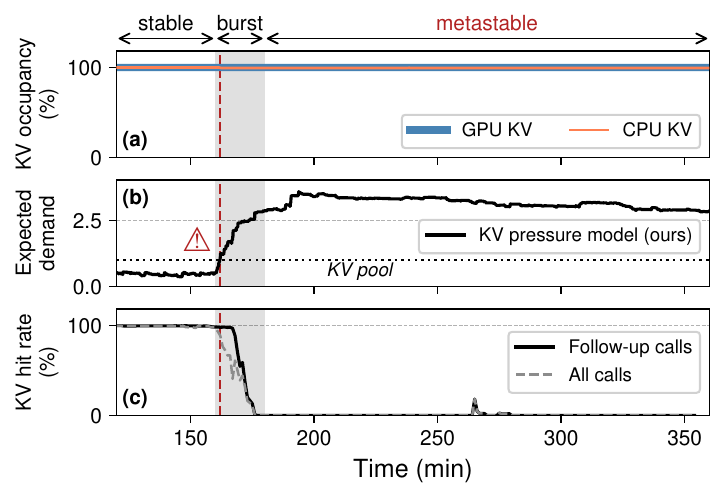}
\vspace{-0.2in}
\caption{One burst run without RampMeter. (b) Our KV pressure model warns of the collapse; occupancy (a) stays full throughout.}
\label{fig:warning}
\end{figure}

To prevent the collapse, a server must detect the risk before it evicts the prefixes that open sessions will reuse.
Figure~\ref{fig:warning} compares three candidate signals over one FreeInference burst run of Section~\ref{sec:agentic-metastability}, from the stable state through the burst into the metastable state.
Total KV occupancy cannot detect the risk, because cached prefixes keep both tiers 99.4--100\% full in the stable state and throughout.
By the time the prefix-cache hit rate falls, the server is already recomputing evicted prefixes, so the signal comes too late to prevent the collapse (Figure~\ref{fig:warning}(c)).
Our KV pressure model, however, estimates the expected KV demand of open sessions and warns of collapse before prefixes are lost (Figure~\ref{fig:warning}(b)).
The estimated demand rises as new sessions arrive and exceeds the KV pool capacity 1.3--6.1 minutes after the burst starts, giving a median warning of 10~minutes before the follow-up call hit rate drops.
Across 466 runs, the model warns of all 60 collapses.

\begin{figure}[t]
\centering
\includegraphics[width=0.35\textwidth]{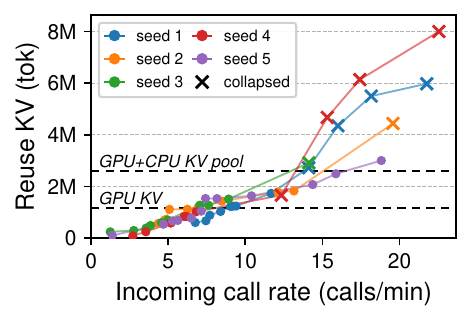}
\vspace{-0.15in}
\caption{KV reused within 30 minutes versus incoming call rate at a steady load (FreeInference, Llama-3.1-70B, five session sets). Crosses mark runs that collapse with the GPU+CPU KV pool.}
\label{fig:reuse-ws}
\end{figure}

Metastable collapse begins when the KV that open sessions will soon reuse no longer fits in the GPU+CPU KV pool.
Figure~\ref{fig:reuse-ws} measures this \textit{reuse working set} at a steady load: at each instant, the KV of sessions that have a call in progress or their next call within 30 minutes.
It grows superlinearly with the incoming call rate, as the KV of single requests does with $\rho$.
Every run whose reuse working set stays below 0.6 of the pool remains healthy, and most runs collapse once it reaches the pool.
The boundary is not sharp: across five session sets, the first collapsed rate sits at 0.64--1.72 of the pool, and one set stays healthy at 1.16.
A server cannot measure this working set online, because it does not know which sessions will return within 30 minutes.
Estimating the future KV demand of open sessions can still warn of a collapse before it occurs.

To this end, we develop a \textit{KV pressure model} that estimates the expected KV demand of all open sessions.
For each session $s$, we estimate its KV demand $v_s$ from its longest observed prompt and the expected KV growth for a prompt of that length.
Sessions with running or waiting calls require their KV, while idle sessions need it only if they return.
As the likelihood of a session returning decreases with the time elapsed since its last call, we weight each session's KV demand by its return probability and sum the expected demand across all open sessions:
\begin{equation}
\begin{aligned}
S(t) &= \sum_{s \in \mathcal{S}_{\mathrm{open}}(t)}
          w_s(t)v_s\\
w_s(t) &=
\begin{cases}
1, & \text{running or waiting}\\
P(\text{return within 24h}\mid d_s) & \text{idle}
\end{cases}
\end{aligned}
\end{equation}
where $d_s$ is the elapsed idle time of session $s$.
We profile return probabilities and expected KV growth offline, using trace days that are excluded from evaluation.
We flag a risk of collapse when $S(t)$ exceeds the KV pool capacity $C_{\mathrm{pool}}$.
At normal load, idle sessions account for about 80\% of $S$.
KV occupancy counts their prefixes but does not tell which will be reused.
Appendix~\ref{app:kv-pressure} details the estimation of per-session KV demand and return probabilities and the contribution of idle sessions.

\takeaway{Unlike current KV occupancy, the expected KV demand of open sessions captures future capacity pressure and provides an early warning of performance collapse.}

\section{Preventing Metastability with RampMeter}\label{sec:prevent}\label{sec:agentic-prevent}

We use session admission control to prevent the feedback loop of prefix eviction and recomputation.
However, KV occupancy cannot guide admission, because the KV pool is nearly full even under normal load, while a drop in prefix-cache hit rate signals that eviction has already occurred.
Instead, RampMeter uses the expected KV demand $S(t)$ to determine when to delay new sessions and protect those already in progress.
Like a freeway ramp meter, which holds cars at the on-ramp so that traffic already on the freeway keeps moving~\cite{cassidy1999some,papageorgiou2002freeway}, \textit{RampMeter} holds new sessions so that sessions in progress keep their prefixes. It keeps goodput after bursts that would otherwise collapse the server, at the cost of delaying new sessions during the burst.

\begin{figure}[t]
\centering
\includegraphics[width=0.50\textwidth]{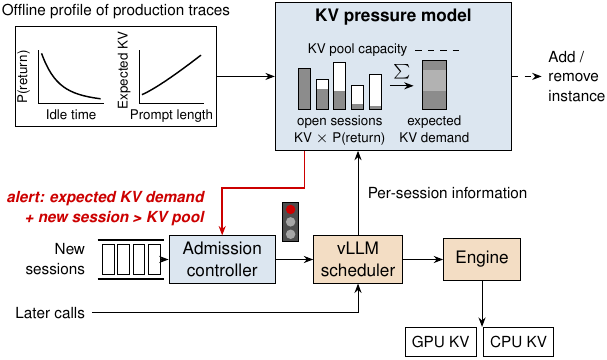}
\vspace{-0.15in}
\caption{RampMeter holds new sessions when their expected KV demand would exceed the GPU+CPU KV pool.}
\label{fig:ramp-system}
\end{figure}

\parhead{Design.} Figure~\ref{fig:ramp-system} shows RampMeter in a serving stack.
A KV capacity estimator combines an offline profile of production traces with per-session information from the vLLM scheduler to compute the expected KV demand $S(t)$ of open sessions.
When admitting a new session would cause the aggregate expected KV demand to exceed the pool capacity ($S(t) +v_{\mathrm{new}} >C$), the estimator alerts the admission controller, which holds new sessions in arrival order and reconsiders them at each scheduling step.
RampMeter delays only the first call of each new session.
Later calls of admitted sessions go directly to the scheduler, because their demand is already counted and delaying them would only prolong their sessions.

The demand estimate uses a 24-hour return horizon, a profiled KV growth estimate, and idle-age bins, as detailed in Appendix~\ref{app:kv-pressure}.
RampMeter maintains $S(t)$ incrementally and groups idle sessions into six idle-time bins; each session moves through at most six bins per idle period, so the update costs amortized constant time per call.
Algorithm~\ref{alg:ramp-meter} in Appendix~\ref{app:kv-pressure} gives the procedure.
The same signal can also tell an autoscaler to add or remove instances.

\begin{figure}[t]
\centering
\includegraphics[width=0.5\textwidth]{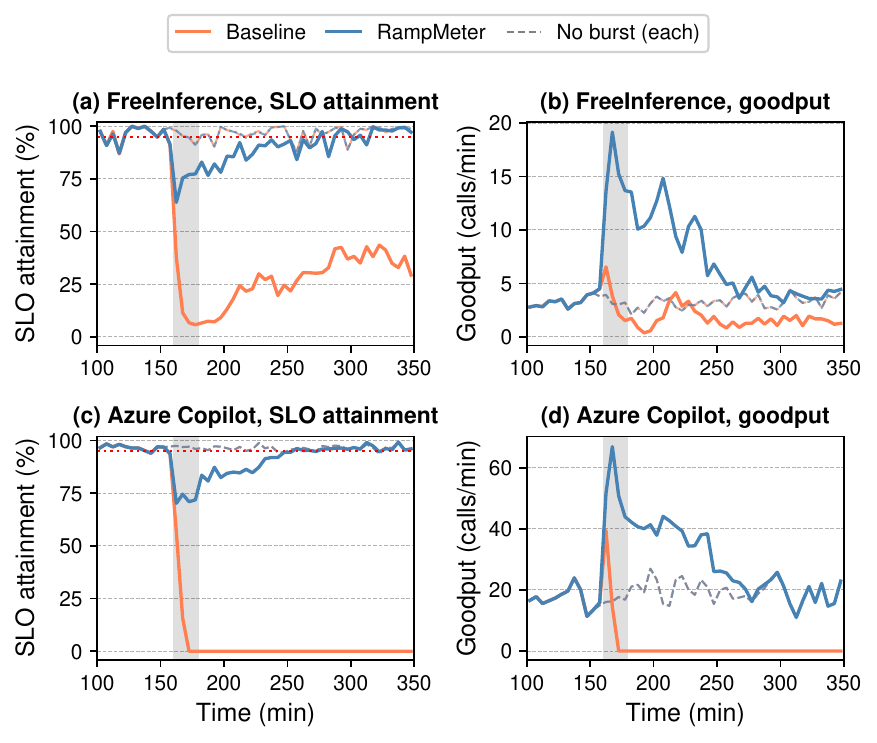}
\vspace{-0.35in}
\caption{SLO attainment and goodput after a burst, for the baseline and RampMeter: (a, b) FreeInference and (c, d) Azure Copilot. The burst is shaded, and dashed lines show runs without the burst.}
\label{fig:ramp-timeline}
\end{figure}

\parhead{Results.}
Figure~\ref{fig:ramp-timeline} shows that RampMeter prevents the collapse.
SLO attainment is the share of calls arriving in each 5-minute window whose TTFT meets the SLO; the TTFT of a held call includes its wait time.
With the baseline, which admits every session at once, attainment drops to 0 on Azure Copilot and to 6\% on FreeInference.
Azure Copilot does not recover before the run ends.
FreeInference returns only to 38\%, because 6 of its 14 seeds recover.

\begin{figure}[t]
\centering
\includegraphics[width=0.5\textwidth]{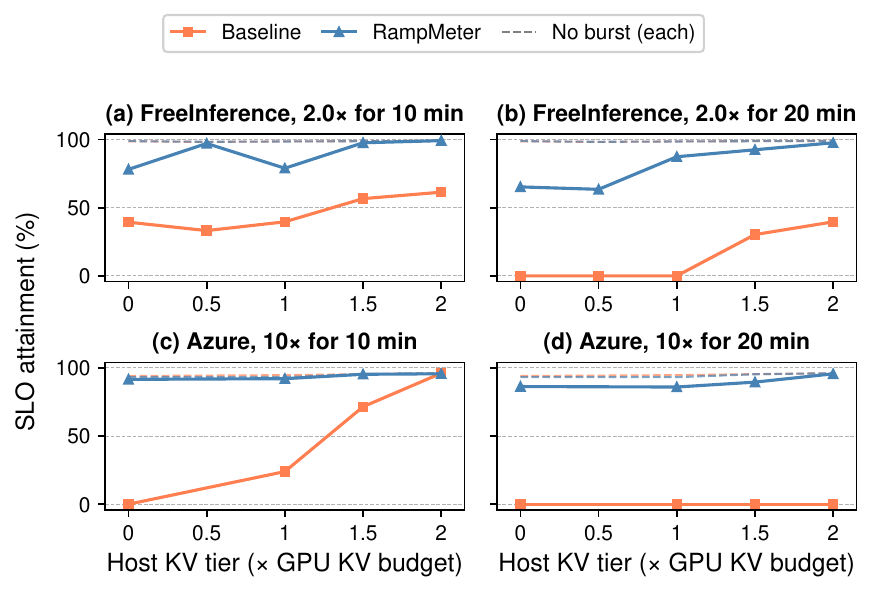}
\vspace{-0.35in}
\caption{SLO attainment after 10- and 20-minute bursts versus host KV tier size, for the baseline and RampMeter: (a, b) FreeInference and (c, d) Azure Copilot. Dashed lines: runs without burst.}
\label{fig:ramp-pool}\label{fig:agentic-host}
\end{figure}

With RampMeter, attainment dips to 64--70\% during the burst and returns to the no-burst level 65 minutes after the burst on Azure Copilot and 135 minutes after on FreeInference.
The cost falls on new sessions arriving during the burst, which wait 22--35 minutes at the median, compared with about 1~minute with the baseline.
Their first calls miss the SLO, but RampMeter delays only first calls, which make up a small share of all calls.
RampMeter begins delaying new sessions within about 3 minutes of the burst start but rarely intervenes under normal load.
Without a burst, it holds only 2 of 181 new sessions on FreeInference, for at most 23\,s, and none on Azure Copilot.

\parhead{Host tier size sweep.} Figure~\ref{fig:ramp-pool} shows that RampMeter works at multiple host tier configurations.
Here, attainment counts calls arriving 130--190 minutes after the burst starts, and the tier size is a multiple of the GPU KV budget.
With the baseline, the server recovers only from the 10-minute burst on Azure Copilot with a 2$\times$ tier.
With RampMeter, attainment stays within 7 points of the no-burst level on Azure Copilot at every tier, even without one.
On FreeInference, RampMeter improves SLO attainment by 38--87 percentage points, but at tiers of 1$\times$ or smaller it can stay up to 35 points below the no-burst level.
Across 35 burst sizes and lengths, only one of 160 runs with RampMeter stays collapsed.
Keeping the expected KV demand below the pool therefore prevents the collapse into the feedback loop, without tuning a threshold per tier.

\begin{figure}[t]
\centering
\includegraphics[width=0.5\textwidth]{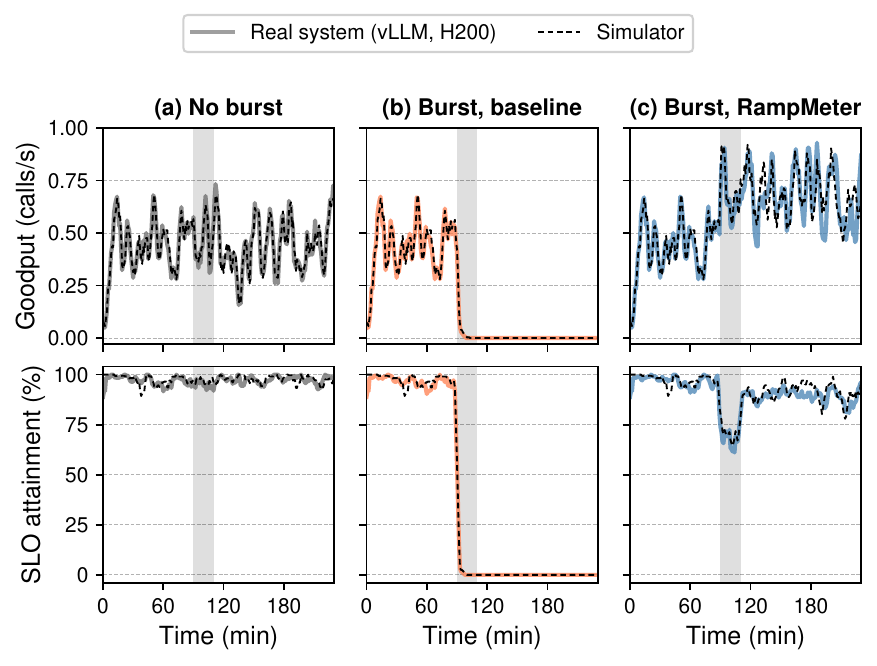}
\vspace{-0.3in}
\caption{Goodput (top) and SLO attainment (bottom) on a real server and in the simulator driven by the same sessions: (a) no burst, (b) a burst with the baseline, and (c) the same burst with RampMeter. The burst is shaded.}
\label{fig:real-vs-sim}
\end{figure}

\parhead{Validation on a real server.}
In Figure~\ref{fig:real-vs-sim}, we confirm both the collapse and RampMeter on a real server running vLLM with Qwen3-30B-A3B on one H200 GPU and a CPU KV tier.
RampMeter runs in front of the engine, where requests are received, so vLLM needs no change.
With the baseline, a 10$\times$ burst for 20 minutes collapses the server within 10 minutes of the burst start, and SLO attainment stays at zero until the run ends.
With RampMeter, the server does not collapse: attainment dips to about 65\% during the burst and returns to about 90\% afterward.
Our simulator, driven by the same sessions, reproduces all three runs: without a burst, both reach a goodput of 0.444 calls/s, and with RampMeter, new sessions that arrive during the burst wait a median of 2{,}795\,s on the real server and 2{,}785\,s in the simulator (Appendix~\ref{app:real}).

\takeaway{By delaying new sessions during bursts, RampMeter prevents metastable collapse while rarely intervening under normal load.}

\section{Related Work}
\label{sec:related-work}

\parhead{Metastable failures and overload control.}
Distributed systems can stay degraded after the trigger is gone, for example through retry storms or cache failures~\cite{bronson2021metastable,huang2022metastable}.
Microservice systems such as Breakwater and DAGOR drop or delay requests when queueing delay or load rises~\cite{cho2020overload,zhou2018overload}.
RampMeter also holds work at the entrance, but it decides based on the KV that sessions will need.
Freeway ramp metering prevents a similar breakdown in traffic by holding cars at the on-ramp~\cite{papageorgiou2002freeway,cassidy1999some}.
We show that agentic LLM serving can become metastable through KV eviction, and adapt ramp metering to prevent it.

\parhead{Queueing and admission control.}
Prior work models LLM serving as a queue whose jobs grow in KV.
Fluid models derive the memory an equilibrium needs and admission policies that respect it~\cite{ao2025optimizing}, and congestion analysis shows how eviction and restart cut throughput~\cite{ao2026service}.
Other work gives stability conditions under KV limits~\cite{nie2026queueing,dong2026flow} and predicts latency for autoscaling~\cite{ramani2026approximate}.
We add bursts and agentic sessions, and show that they can make a server metastable.

\parhead{Batching and KV management.}
Inference throughput depends in part on CPU provisioning~\cite{chung2026characterizing} and data placement across memory tiers~\cite{saxena2026boost,ju2027tilelens}.
Serving systems raise throughput with iteration-level batching and paged KV~\cite{yu2022orca,kwon2023efficient}, separate prefill from decode with chunked prefill or disaggregation~\cite{agrawal2024taming,zhong2024distserve}, and keep KV across turns in host or distributed storage~\cite{gao2024cost,qin2026mooncake}.
We take these mechanisms as given and ask how much load a server running them can carry within its SLO.

\parhead{Agentic and multi-turn serving.}
InferCept handles calls that pause for tools, Continuum sets a time-to-live on retained KV~\cite{abhyankar2024infercept,li2025continuum}, and AgentServeSim simulates agent programs to compare retention, routing, and scheduling policies~\cite{rajib2026agentservesim}.
These works, along with Autellix and KVFlow~\cite{luo2025autellix,pan2026kvflow}, decide how to schedule or what to keep for each session.
We study what happens to the whole server when retained KV and returning turns experience a burst, and we prevent collapse with RampMeter.

\parhead{Workload variability, simulation, and routing.}
BurstGPT and ServeGen characterize how production load varies~\cite{wang2025burstgpt,xiang2026servegen}, and Vidur and trace-based agentic simulation evaluate serving systems in simulation~\cite{agrawal2024vidur,kim2026characterizing}.
Llumnix and Preble balance load and place requests near their cached prefixes~\cite{sun2024llumnix,srivatsa2025preble}.

\parhead{Concurrent work.}
Several groups independently observed persistent disruptions to prefix reuse after brief bursts in agentic serving~\cite{lu2026cache,valse2026inside,huang2026bursts}.
Downshift links a similar collapse to repeated preemptions~\cite{zhou2026downshift}.
For admission, Tandem counts the full KV footprint of programs awaiting tool results~\cite{namboori2026tandem}, while CARTA estimates idle sessions' KV usage after context compaction~\cite{shi2026carta}.
SALT~\cite{dai2026salt} and RampMeter weight idle sessions' KV demand by return probability.
SALT rejects new sessions beyond a concurrency limit based on lifetime-average KV usage.
RampMeter delays new sessions that would push total expected KV demand above capacity.
We also show that KV demand grows superlinearly with load, so even non-agentic servers can approach saturation despite ample free GPU memory.

\section{Conclusion}\label{sec:conclusion}

We model and characterize how KV demand grows superlinearly with load, requiring headroom to meet latency SLOs and recover from bursts.
In agentic serving, a burst can trigger prefix evictions and recomputation, thereby sustaining a performance collapse even after the burst ends.
KV occupancy alone cannot reveal this risk because retained prefixes can fill the cache even under normal load.
Our KV pressure model estimates the future KV demand of open sessions to provide early warning.
RampMeter uses this estimate to delay new sessions and prevent the feedback loop of eviction and recomputation.

\bibliography{refs}

\begin{thebibliography}{43}
\providecommand{\natexlab}[1]{#1}
\providecommand{\url}[1]{\texttt{#1}}
\expandafter\ifx\csname urlstyle\endcsname\relax
  \providecommand{\doi}[1]{doi: #1}\else
  \providecommand{\doi}{doi: \begingroup \urlstyle{rm}\Url}\fi

\bibitem[Abhyankar et~al.(2024)Abhyankar, He, Srivatsa, Zhang, and
  Zhang]{abhyankar2024infercept}
Abhyankar, R., He, Z., Srivatsa, V., Zhang, H., and Zhang, Y.
\newblock Infercept: Efficient intercept support for augmented large language
  model inference.
\newblock \emph{arXiv preprint arXiv:2402.01869}, 2024.

\bibitem[Agrawal et~al.(2024{\natexlab{a}})Agrawal, Kedia, Mohan, Panwar,
  Kwatra, Gulavani, Ramjee, and Tumanov]{agrawal2024vidur}
Agrawal, A., Kedia, N., Mohan, J., Panwar, A., Kwatra, N., Gulavani, B.~S.,
  Ramjee, R., and Tumanov, A.
\newblock Vidur: A large-scale simulation framework for llm inference.
\newblock \emph{Proceedings of Machine Learning and Systems}, 6:\penalty0
  351--366, 2024{\natexlab{a}}.

\bibitem[Agrawal et~al.(2024{\natexlab{b}})Agrawal, Kedia, Panwar, Mohan,
  Kwatra, Gulavani, Tumanov, and Ramjee]{agrawal2024taming}
Agrawal, A., Kedia, N., Panwar, A., Mohan, J., Kwatra, N., Gulavani, B.,
  Tumanov, A., and Ramjee, R.
\newblock Taming $\{$Throughput-Latency$\}$ tradeoff in $\{$LLM$\}$ inference
  with $\{$Sarathi-Serve$\}$.
\newblock In \emph{18th USENIX symposium on operating systems design and
  implementation (OSDI 24)}, pp.\  117--134, 2024{\natexlab{b}}.

\bibitem[Ao et~al.(2025)Ao, Luo, Simchi-Levi, and Wang]{ao2025optimizing}
Ao, R., Luo, G., Simchi-Levi, D., and Wang, X.
\newblock Optimizing llm inference: Fluid-guided online scheduling with memory
  constraints.
\newblock \emph{arXiv preprint arXiv:2504.11320}, 2025.

\bibitem[Ao et~al.(2026)Ao, Dong, Luo, and Simchi-Levi]{ao2026service}
Ao, R., Dong, J., Luo, G., and Simchi-Levi, D.
\newblock Service-induced congestion in memory-constrained llm serving.
\newblock \emph{arXiv preprint arXiv:2606.15555}, 2026.

\bibitem[Bronson et~al.(2021)Bronson, Aghayev, Charapko, and
  Zhu]{bronson2021metastable}
Bronson, N., Aghayev, A., Charapko, A., and Zhu, T.
\newblock Metastable failures in distributed systems.
\newblock In \emph{Proceedings of the Workshop on Hot Topics in Operating
  Systems (HotOS)}, pp.\  221--227, 2021.

\bibitem[Cassidy \& Bertini(1999)Cassidy and Bertini]{cassidy1999some}
Cassidy, M.~J. and Bertini, R.~L.
\newblock Some traffic features at freeway bottlenecks.
\newblock \emph{Transportation Research Part B: Methodological}, 33\penalty0
  (1):\penalty0 25--42, 1999.

\bibitem[Cho et~al.(2020)Cho, Saeed, Fried, Park, Alizadeh, and
  Belay]{cho2020overload}
Cho, I., Saeed, A., Fried, J., Park, S.~J., Alizadeh, M., and Belay, A.
\newblock Overload control for $\{$$\mu$s-scale$\}$$\{$RPCs$\}$ with
  breakwater.
\newblock In \emph{14th USENIX Symposium on Operating Systems Design and
  Implementation (OSDI 20)}, pp.\  299--314, 2020.

\bibitem[Chung et~al.(2026)Chung, Jia, Jezghani, and
  Kim]{chung2026characterizing}
Chung, E., Jia, Y., Jezghani, A., and Kim, H.
\newblock Characterizing {CPU}-induced slowdowns in multi-{GPU} {LLM}
  inference.
\newblock In \emph{2026 IEEE International Symposium on Workload
  Characterization (IISWC)}, pp.\  58--71, 2026.
\newblock \doi{10.1109/IISWC71020.2026.00017}.

\bibitem[Dai et~al.(2026)Dai, Hao, Zhang, Li, Yang, He, and Wang]{dai2026salt}
Dai, J., Hao, M., Zhang, W., Li, J., Yang, H., He, H., and Wang, D.
\newblock {SALT}: Fail-fast session admission for prefix-cached {LLM} serving
  under overload.
\newblock \emph{arXiv preprint arXiv:2612.11196}, 2026.

\bibitem[Dong \& Cao(2026)Dong and Cao]{dong2026flow}
Dong, Z. and Cao, J.
\newblock Flow-controlled scheduling for llm inference with provable stability
  guarantees.
\newblock \emph{arXiv preprint arXiv:2604.11001}, 2026.

\bibitem[Gao et~al.(2024)Gao, He, Sharma, Kang, Jevdjic, Deng, Yang, Yu, and
  Zuo]{gao2024cost}
Gao, B., He, Z., Sharma, P., Kang, Q., Jevdjic, D., Deng, J., Yang, X., Yu, Z.,
  and Zuo, P.
\newblock $\{$Cost-Efficient$\}$ large language model serving for multi-turn
  conversations with $\{$CachedAttention$\}$.
\newblock In \emph{2024 USENIX annual technical conference (USENIX ATC 24)},
  pp.\  111--126, 2024.

\bibitem[Huang et~al.(2022)Huang, Magnusson, Muralikrishna, Estyak, Isaacs,
  Aghayev, Zhu, and Charapko]{huang2022metastable}
Huang, L., Magnusson, M., Muralikrishna, A.~B., Estyak, S., Isaacs, R.,
  Aghayev, A., Zhu, T., and Charapko, A.
\newblock Metastable failures in the wild.
\newblock In \emph{16th USENIX Symposium on Operating Systems Design and
  Implementation (OSDI)}, pp.\  73--90, 2022.

\bibitem[Huang \& Liu(2026)Huang and Liu]{huang2026bursts}
Huang, W. and Liu, J.
\newblock Bursts that outlast themselves: Persistent degradation in
  prefix-cached agent serving.
\newblock \emph{arXiv preprint arXiv:2611.13412}, 2026.

\bibitem[Ju et~al.(2027)Ju, Chung, Taneja, Saxena, Jeong, Kim, and
  Qureshi]{ju2027tilelens}
Ju, J.~H., Chung, E., Taneja, H., Saxena, A., Jeong, S., Kim, H., and Qureshi,
  M.~K.
\newblock {TileLens}: Efficiently using large-granularity memory systems with
  transparent two-dimensional memory layout.
\newblock In \emph{2027 IEEE International Symposium on High Performance
  Computer Architecture (HPCA)}. IEEE, 2027.

\bibitem[Kim et~al.(2026)Kim, Singh, Min, Kim, Park, and
  Maeng]{kim2026characterizing}
Kim, D., Singh, P., Min, Y., Kim, J., Park, J., and Maeng, K.
\newblock Characterizing how complex agentic ai systems handle general tasks: A
  trace-based simulation study.
\newblock IEEE International Symposium on Workload Characterization (IISWC),
  2026.

\bibitem[Kwon et~al.(2023)Kwon, Li, Zhuang, Sheng, Zheng, Yu, Gonzalez, Zhang,
  and Stoica]{kwon2023efficient}
Kwon, W., Li, Z., Zhuang, S., Sheng, Y., Zheng, L., Yu, C.~H., Gonzalez, J.,
  Zhang, H., and Stoica, I.
\newblock Efficient memory management for large language model serving with
  pagedattention.
\newblock In \emph{Proceedings of the 29th symposium on operating systems
  principles}, pp.\  611--626, 2023.

\bibitem[Li et~al.(2025)Li, He, Mang, Zhang, Mao, Chen, Zhou, Zhang, Cheung,
  Gonzalez, et~al.]{li2025continuum}
Li, H., He, R., Mang, Q., Zhang, Q., Mao, H., Chen, X., Zhou, H., Zhang, H.,
  Cheung, A., Gonzalez, J., et~al.
\newblock Continuum: Efficient and robust multi-turn llm agent scheduling with
  kv cache time-to-live.
\newblock \emph{arXiv preprint arXiv:2511.02230}, 2025.

\bibitem[Liu et~al.(2026)Liu, Qiu, Goiri, Fonseca, Bianchini, and
  Choukse]{liu2026agentic}
Liu, B., Qiu, H., Goiri, {\'I}., Fonseca, R., Bianchini, R., and Choukse, E.
\newblock Agentic coding in the wild: Characterizing github copilot traces at
  production scale.
\newblock \emph{arXiv preprint arXiv:2608.00101}, 2026.

\bibitem[Lu et~al.(2026)Lu, Zhou, Lin, and Ustiugov]{lu2026cache}
Lu, C., Zhou, B., Lin, Y., and Ustiugov, D.
\newblock When cache pressure becomes a trap: Metastability in agent serving.
\newblock \emph{arXiv preprint arXiv:2611.02543}, 2026.

\bibitem[Luo et~al.(2025)Luo, Shi, Cai, Zhang, Wong, Wang, Wang, Huang, Chen,
  Gonzalez, et~al.]{luo2025autellix}
Luo, M., Shi, X., Cai, C., Zhang, T., Wong, J., Wang, Y., Wang, C., Huang, Y.,
  Chen, Z., Gonzalez, J.~E., et~al.
\newblock Autellix: An efficient serving engine for llm agents as general
  programs.
\newblock \emph{arXiv preprint arXiv:2502.13965}, 2025.

\bibitem[Namboori et~al.(2026)Namboori, Bari, Deshmukh, Parayil, Mallick,
  Jacobs, Mastorakis, St.~Amant, R{\"u}hle, and Rajmohan]{namboori2026tandem}
Namboori, K., Bari, A., Deshmukh, D., Parayil, A., Mallick, A., Jacobs, S.,
  Mastorakis, S., St.~Amant, R., R{\"u}hle, V., and Rajmohan, S.
\newblock {Tandem}: Keeping every agent program fast with program-aware {KV}
  reuse.
\newblock \emph{arXiv preprint arXiv:2612.14344}, 2026.

\bibitem[Nie et~al.(2026)Nie, Si, and Zhou]{nie2026queueing}
Nie, C., Si, N., and Zhou, Z.
\newblock A queueing-theoretic framework for stability analysis of llm
  inference with kv cache memory constraints.
\newblock \emph{arXiv preprint arXiv:2605.04595}, 2026.

\bibitem[Nixon et~al.(2026{\natexlab{a}})Nixon, Durbin, Standhartinger, Gunawi,
  and Yang]{chutes2025metadata}
Nixon, W., Durbin, J., Standhartinger, F., Gunawi, H.~S., and Yang, J.
\newblock A year in llm serving: Workload evolution, caching and
  load-balancing.
\newblock \emph{arXiv preprint arXiv:2608.13573}, 2026{\natexlab{a}}.

\bibitem[Nixon et~al.(2026{\natexlab{b}})Nixon, Tian, Zheng, Gunawi, and
  Yang]{freeinference2026requests}
Nixon, W., Tian, M., Zheng, Y., Gunawi, H.~S., and Yang, J.
\newblock From requests to sessions: A large-scale characterization of
  human-driven agentic workloads.
\newblock 2026{\natexlab{b}}.

\bibitem[{NVIDIA}(2026)]{aisimulate}
{NVIDIA}.
\newblock {AISimulate}.
\newblock \url{https://github.com/ai-dynamo/aisimulate}, 2026.

\bibitem[Pan et~al.(2026)Pan, PATEL, Shen, Hu, Guan, Li, Qin, Wang, and
  Ding]{pan2026kvflow}
Pan, Z., PATEL, A.~D., Shen, Y., Hu, Z., Guan, Y., Li, W.-L., Qin, L., Wang,
  Y., and Ding, Y.
\newblock Kvflow: Efficient prefix caching for accelerating llm-based
  multi-agent workflows.
\newblock \emph{Advances in Neural Information Processing Systems},
  38:\penalty0 126246--126265, 2026.

\bibitem[Papageorgiou \& Kotsialos(2002)Papageorgiou and
  Kotsialos]{papageorgiou2002freeway}
Papageorgiou, M. and Kotsialos, A.
\newblock Freeway ramp metering: An overview.
\newblock \emph{IEEE transactions on intelligent transportation systems},
  3\penalty0 (4):\penalty0 271--281, 2002.

\bibitem[Qin et~al.(2026)Qin, Li, He, Cui, Tang, Ren, Ma, Cai, Zhang, Zhang,
  et~al.]{qin2026mooncake}
Qin, R., Li, Z., He, W., Cui, J., Tang, H., Ren, F., Ma, T., Cai, S., Zhang,
  Y., Zhang, M., et~al.
\newblock Mooncake: A kvcache-centric disaggregated architecture for llm
  serving.
\newblock \emph{ACM Transactions on Storage}, 22\penalty0 (4):\penalty0 1--38,
  2026.

\bibitem[Rajib et~al.(2026)Rajib, Zheng, and Lou]{rajib2026agentservesim}
Rajib, R.~H., Zheng, M., and Lou, Q.
\newblock Agentservesim: A hardware-aware simulator for multi-turn llm agent
  serving.
\newblock \emph{arXiv preprint arXiv:2606.09613}, 2026.

\bibitem[Ramani \& Tantawi(2026)Ramani and Tantawi]{ramani2026approximate}
Ramani, V. and Tantawi, A.~N.
\newblock An approximate queueing model of llm inference serving for slo-driven
  autoscaling.
\newblock \emph{arXiv preprint arXiv:2609.20957}, 2026.

\bibitem[Saxena et~al.(2026)Saxena, Ju, Taneja, Tsai, Jaleel, Kozyrakis, and
  Qureshi]{saxena2026boost}
Saxena, A., Ju, J.~H., Taneja, H., Tsai, P.-A., Jaleel, A., Kozyrakis, C., and
  Qureshi, M.
\newblock {BOOST}: Concurrent access to host memory and {HBM} to accelerate
  {LLM} inference.
\newblock \emph{arXiv preprint arXiv:2609.13592}, 2026.

\bibitem[Shi et~al.(2026)Shi, Li, and Liu]{shi2026carta}
Shi, Y., Li, J., and Liu, Y.
\newblock {CARTA}: Coordinating session admission, context compaction, and
  cache eviction for memory-constrained {LLM} agent serving.
\newblock \emph{arXiv preprint arXiv:2612.14381}, 2026.

\bibitem[Srivatsa et~al.(2025)Srivatsa, He, Abhyankar, Li, and
  Zhang]{srivatsa2025preble}
Srivatsa, V., He, Z., Abhyankar, R., Li, D., and Zhang, Y.
\newblock Preble: Efficient distributed prompt scheduling for llm serving.
\newblock In \emph{International conference on learning representations},
  volume 2025, pp.\  37057--37082, 2025.

\bibitem[Stojkovic et~al.(2025)Stojkovic, Zhang, Goiri, Torrellas, and
  Choukse]{stojkovic2025dynamollm}
Stojkovic, J., Zhang, C., Goiri, {\'I}., Torrellas, J., and Choukse, E.
\newblock Dynamollm: Designing llm inference clusters for performance and
  energy efficiency.
\newblock In \emph{2025 IEEE International Symposium on High Performance
  Computer Architecture (HPCA)}, pp.\  1348--1362. IEEE, 2025.

\bibitem[Sun et~al.(2024)Sun, Huang, Zhao, Xiao, Zhang, Li, and
  Lin]{sun2024llumnix}
Sun, B., Huang, Z., Zhao, H., Xiao, W., Zhang, X., Li, Y., and Lin, W.
\newblock Llumnix: Dynamic scheduling for large language model serving.
\newblock In \emph{18th USENIX symposium on operating systems design and
  implementation (OSDI 24)}, pp.\  173--191, 2024.

\bibitem[Valse \& Jannesari(2026)Valse and Jannesari]{valse2026inside}
Valse, A. and Jannesari, A.
\newblock Inside the trap: A renewal law for prefix-cache collapse in {LLM}
  agent serving.
\newblock \emph{arXiv preprint arXiv:2611.08902}, 2026.

\bibitem[Wang et~al.(2025)Wang, Chen, Li, Kang, Fang, Zhou, Zheng, Tang, He,
  Guo, et~al.]{wang2025burstgpt}
Wang, Y., Chen, Y., Li, Z., Kang, X., Fang, Y., Zhou, Y., Zheng, Y., Tang, Z.,
  He, X., Guo, R., et~al.
\newblock Burstgpt: A real-world workload dataset to optimize llm serving
  systems.
\newblock In \emph{Proceedings of the 31st ACM SIGKDD Conference on Knowledge
  Discovery and Data Mining V. 2}, pp.\  5831--5841, 2025.

\bibitem[Xiang et~al.(2026)Xiang, Li, Qian, Zhang, Yu, Zhai, Jin, and
  Zhou]{xiang2026servegen}
Xiang, Y., Li, X., Qian, K., Zhang, Y., Yu, W., Zhai, E., Jin, X., and Zhou, J.
\newblock $\{$ServeGen$\}$: Workload characterization and generation of large
  language model serving in production.
\newblock In \emph{23rd USENIX Symposium on Networked Systems Design and
  Implementation (NSDI 26)}, pp.\  1845--1859, 2026.

\bibitem[Yu et~al.(2022)Yu, Jeong, Kim, Kim, and Chun]{yu2022orca}
Yu, G.-I., Jeong, J.~S., Kim, G.-W., Kim, S., and Chun, B.-G.
\newblock Orca: A distributed serving system for $\{$Transformer-Based$\}$
  generative models.
\newblock In \emph{16th USENIX symposium on operating systems design and
  implementation (OSDI 22)}, pp.\  521--538, 2022.

\bibitem[Zhong et~al.(2024)Zhong, Liu, Chen, Hu, Zhu, Liu, Jin, and
  Zhang]{zhong2024distserve}
Zhong, Y., Liu, S., Chen, J., Hu, J., Zhu, Y., Liu, X., Jin, X., and Zhang, H.
\newblock $\{$DistServe$\}$: Disaggregating prefill and decoding for
  goodput-optimized large language model serving.
\newblock In \emph{18th USENIX symposium on operating systems design and
  implementation (OSDI 24)}, pp.\  193--210, 2024.

\bibitem[Zhou et~al.(2018)Zhou, Chen, Lin, Wang, She, Liu, Gu, Ooi, and
  Yang]{zhou2018overload}
Zhou, H., Chen, M., Lin, Q., Wang, Y., She, X., Liu, S., Gu, R., Ooi, B.~C.,
  and Yang, J.
\newblock Overload control for scaling wechat microservices.
\newblock In \emph{Proceedings of the ACM Symposium on Cloud Computing}, pp.\
  149--161, 2018.

\bibitem[Zhou et~al.(2026)Zhou, Zhang, Wu, Wang, Nixon, Su, and
  Yang]{zhou2026downshift}
Zhou, T., Zhang, Y., Wu, T., Wang, Z., Nixon, W., Su, Z., and Yang, J.
\newblock {Downshift}: Dynamic {KV} cache quantization to avoid preemption in
  {LLM} serving.
\newblock \emph{arXiv preprint arXiv:2612.18060}, 2026.

\end{thebibliography}
\bibliographystyle{preprint}

\section*{AI Usage Disclosure}\label{sec:ai_usage}
We used Claude Code (Opus 5.5) to revise the manuscript, modify and debug simulations, and format figures.
We used OpenAI Codex to edit the manuscript and check equations, citations, and cross-references.

\clearpage
\appendix
\section{Analytical Model Details}
\label{app:model}

\parhead{Step time.}
For a fixed model, hardware configuration, TP degree, and context length, the decode step time is
$$
\mathrm{TBT}(B)=\alpha+\beta B+f(B),
$$

$$
f(B)=\begin{cases}0, & \text{dense model},\\ c\left(1-e^{-dB}\right), & \text{MoE model}.\end{cases}
$$
For MoE models, $f(B)$ captures the additional expert-weight access cost as the set of accessed experts expands and eventually saturates; $c$ sets the magnitude of this cost and $d$ how quickly it saturates.

\parhead{Batch size and KV capacity.}
Each decode step produces B output tokens, giving a token throughput of $B/TBT(B)$. With a fixed output length per request, the average request completion rate can be approximated as follows. We present the derivation for dense models; for MoE models, we include $f(B)$ in the TBT expression and follow the same steps, solving numerically where needed.

$$
\mu(B)=\frac{B}{L_{\mathrm{out}}(\alpha+\beta B)}.
$$

To sustain a constant arrival rate $\lambda$, the average completion rate must equal the arrival rate. The batch size satisfying $\mu(B)=\lambda$ is therefore

$$
B(\lambda)=
\frac{\alpha L_{\mathrm{out}}\lambda}
{1-\beta L_{\mathrm{out}}\lambda},
\qquad
\beta L_{\mathrm{out}}\lambda<1.
$$

We define the \textit{normalized throughput} $\rho=\beta L_{\mathrm{out}}\lambda$,
the request throughput relative to the peak decode throughput $1/(\beta L_{\mathrm{out}})$.
At equilibrium, $\rho=\beta B/\mathrm{TBT}(B)$, the fraction of each decode step spent
on per-request KV reads; sustaining a higher $\rho$ requires a larger batch and hence
more KV capacity.

Approximating the effective KV footprint per request as $k$, the required KV capacity is the batch size multiplied by $k$. Here, $k$ represents the KV footprint of an active request under the fixed input/output-length setting.

$$
C(\lambda)=kB(\lambda)
=\frac{k\alpha L_{\mathrm{out}}\lambda}
{1-\beta L_{\mathrm{out}}\lambda}.
$$

\parhead{Sensitivity to load.}
The slope of this curve indicates how much additional KV capacity is needed to accommodate a small increase in arrival rate:

$$
\frac{dC}{d\lambda}
=\frac{k\alpha L_{\mathrm{out}}}
{\left(1-\beta L_{\mathrm{out}}\lambda\right)^2}.
$$

The same increase in arrival rate therefore requires substantially more KV capacity when the server is already operating at high load. This slope describes the sensitivity of capacity requirements to sustained load increases; we examine transient KV usage and recovery after bursts in subsequent subsections.

\section{Local Recovery Dynamics and Their Limits}
\label{app:recovery}

\parhead{Fluid assumptions.}
Consider a single replica with fixed output length $L_{\mathrm{out}}$ and a constant KV footprint $k$ per active request.
Each decode step takes $\alpha+\beta B$ seconds, where $\alpha,\beta>0$.
We consider an equilibrium with spare KV capacity, no admission queue, and no KV recomputation.
The continuous state $C=kB$ obeys
\[
\dot C=k\bigl[\lambda-\mu(C)\bigr],\qquad
\mu(C)=\frac{C/k}{L_{\mathrm{out}}(\alpha+\beta C/k)}.
\]
This model approximates average workload evolution; it does not describe exact request completions for deterministic-length requests.

\parhead{Linearization.}
Let $C^*$ satisfy $\lambda=\mu(C^*)$, and let $\delta C=C-C^*$ after the arrival rate returns to its baseline.
A first-order expansion gives
\[
\dot{\delta C}
=-k\mu'(C^*)\delta C+O\bigl((\delta C)^2\bigr).
\]
Consequently, if $\mu'(C^*)>0$, the equilibrium is locally stable and the linearized solution is
\[
\delta C(t)\approx\delta C(0)e^{-t/\tau},\qquad
\tau=\frac{1}{k\mu'(C^*)}.
\]
The approximation applies to small deviations after restoration of the baseline arrival rate, not to arbitrary bursts or capacity-limit crossings.

\parhead{Affine-model relaxation time.}
Differentiating the completion-rate approximation yields
\[
\mu'(C)=\frac{\alpha}
{kL_{\mathrm{out}}(\alpha+\beta C/k)^2}.
\]
For $\rho=\lambda\beta L_{\mathrm{out}}<1$, the equilibrium satisfies
\[
B^*=\frac{\alpha L_{\mathrm{out}}\lambda}{1-\rho},\qquad
\mathrm{TBT}^*=\alpha+\beta B^*=\frac{\alpha}{1-\rho}.
\]
Substitution gives
\[
\tau=\frac{L_{\mathrm{out}}(\alpha+\beta B^*)^2}{\alpha}
=\frac{\alpha L_{\mathrm{out}}}{(1-\rho)^2},\quad
\frac{\tau}{L_{\mathrm{out}}\mathrm{TBT}^*}=\frac{1}{1-\rho}.
\]
Thus the model predicts slower local recovery near saturation, not a new instability threshold below saturation.
The deviation falls to $e^{-1}$ of its initial value after one relaxation time in the linearized model.
For MoE or other non-affine service curves, the general derivative-based expression applies only where a differentiable fluid approximation and an interior equilibrium are justified.

Since KV fills at $\rho_{\mathrm{cap}}$, the local recovery time constant is bounded by $T^*/(1-\rho_{\mathrm{cap}})$.
For Llama-3.1-70B on H200, this bound varies little with context length, ranging from 2.9 to 3.2 request lifetimes across 8K--128K tokens.
Longer contexts increase the per-request KV read cost but proportionally reduce the number of requests that fit in memory.

\parhead{MoE models and aggregated serving.}
For the MoE server in Figure~\ref{fig:burst-recovery}(a), recovery still depends on how much throughput the server gains from a larger batch.
Let $\mu(B)$ denote the completion rate as a function of batch size $B=C/k$.
Once arrivals return to baseline, the server clears a small excess of $\Delta B$ requests at a rate of approximately $\mu'(B^*)\Delta B$ requests per second.

Each decode step produces $B$ tokens in $\alpha+f(B)+\beta B$ seconds, where $f(B)$ accounts for expert activation (Section~\ref{sec:throughput-capacity}).
If prefill takes an average of $T_{\mathrm{pf}}$ GPU seconds per request, we estimate that a fraction $1-\lambda T_{\mathrm{pf}}$ of GPU time remains for decode.
Multiplying the decode token rate by this fraction and dividing by the output length gives the completion rate
\[
\mu(B)=\frac{(1-\lambda T_{\mathrm{pf}})\,B}{L_{\mathrm{out}}\bigl(\alpha+f(B)+\beta B\bigr)}.
\]
We solve $\mu(B^*)=\lambda$ and compute $\tau=1/\mu'(B^*)$ with $\lambda$ held fixed.
Here $\rho=\lambda(T_{\mathrm{pf}}+\beta L_{\mathrm{out}})$ includes prefill.
For a dense model ($f=0$), $\tau/T^*=1/(1-\rho)$ still holds when $T^*$ counts only the GPU time spent decoding.
The elapsed time to decode a request also includes pauses for prefill.

\parhead{Three distinct failure conditions.}
Even at peak throughput, a server accumulates a backlog if the arrival rate stays above capacity.
At a sustainable average load, requests can still miss their latency SLOs while waiting behind a burst.
KV pressure can also reduce throughput itself by forcing the server to transfer KV or recompute evicted prefixes.
The local model omits this extra work, so it cannot predict whether a burst will trigger a persistent collapse.
To distinguish a slow drain from a loss of serving capacity, we compare goodput and prefix-cache hit rates in runs with and without a burst at the same baseline load (Section~\ref{sec:agentic-metastability}).

\section{Input and Output Lengths}\label{sec:request-lengths}\label{app:request-lengths}

\begin{figure}[t]
    \centering
    \includegraphics[width=0.5\textwidth]{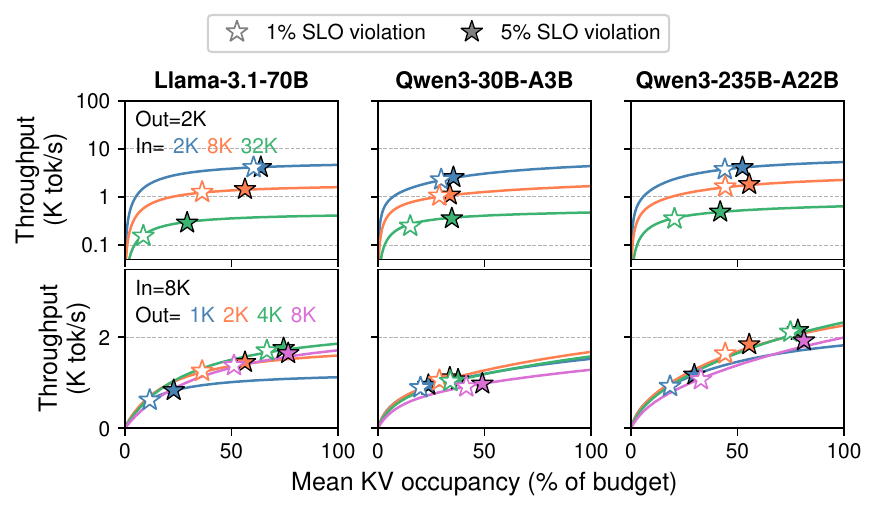}
    \vspace{-0.35in}
    \caption{Output-token throughput versus mean KV occupancy as the mean input length (top, log scale) or the mean output length (bottom) changes. Lines are the analytical model; stars mark 1\% and 5\% SLO violation.}
    \label{fig:length-means}
\end{figure}

Request lengths also move the operating point and $\lambda_{SLO}$. Figure~\ref{fig:length-means} shows how throughput and the KV occupancy at which the SLO breaks change with the mean input and output lengths under Poisson arrivals.

\begin{figure}[t]
\centering
\includegraphics[width=0.5\textwidth]{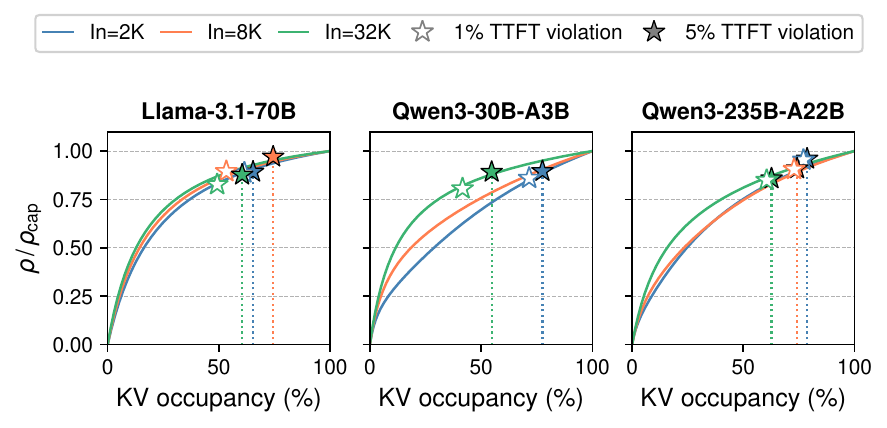}
\vspace{-0.3in}
\caption{Normalized throughput $\rho/\rho_{\mathrm{cap}}$ versus mean KV occupancy for 2K-, 8K-, and 32K-token inputs. Stars mark 1\% and 5\% TTFT violation, and dotted lines drop the 5\% points to KV axis.}
\label{fig:length-normalized}
\end{figure}

\parhead{Impact of sequence lengths.}
Increasing input length from 2K to 32K tokens reduces SLO-compliant throughput by a factor of 7--14 as prefill work and KV demand increase.
Increasing output length from 1K to 4K tokens amortizes prefill costs and improves throughput by up to 2.1$\times$.
At 8K, throughput drops by 6--11\% as requests hold KV longer.
The TTFT SLO breaks at 0.86--0.97 of $\rho_{\mathrm{cap}}$, while KV occupancy ranges from 55\% to 79\% (Figure~\ref{fig:length-normalized}).

\takeaway{Longer inputs lower the throughput a server sustains within the SLO, while throughput peaks at a moderate output length.}

\section{Multiple Nodes}\label{app:scaleout}

\begin{figure}[h]
    \centering
    \includegraphics[width=0.5\textwidth]{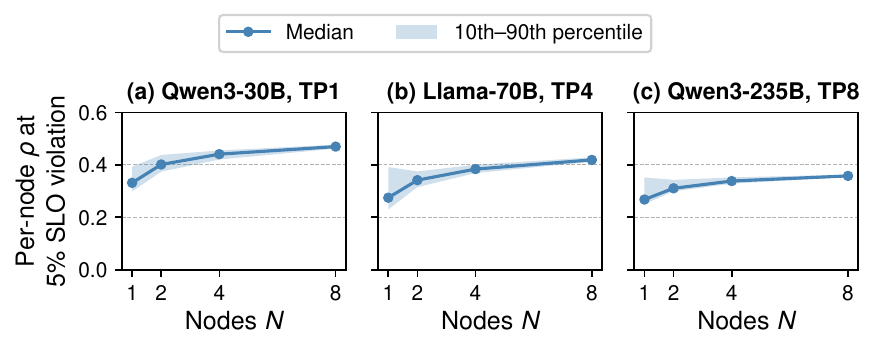}
    \vspace{-0.3in}
    \caption{Per-node normalized throughput at 5\% SLO violation versus node count on the Azure Copilot trace, with each node serving a different part of the trace.}
    \label{fig:scaleout-fixed}
\end{figure}

Adding nodes lowers the headroom each node needs, because bursts at different nodes rarely line up and one router spreads them across all nodes. Figure~\ref{fig:scaleout-fixed} shows this on the Azure Copilot trace, where each node serves a different window of the trace at the same per-node load, and a least-outstanding router places calls on nodes that share one host tier. From one node to eight, the per-node $\rho$ at 5\% SLO violation rises by 34--53\%.

\section{Real System Validation}\label{app:real}
RampMeter prevents persistent collapse in both our H200 experiment and the corresponding simulation (Figure~\ref{fig:real-vs-sim}).
Under the baseline, a 20-minute burst of new sessions drives TTFT SLO attainment to zero for the rest of the run.
With RampMeter, attainment dips to about 65\% during the burst and returns to about 90\% afterward.

\parhead{Admission outside vLLM.}
We run RampMeter in the trace replayer, so vLLM requires no changes.
A request router or API gateway can host the same logic if each request carries a session identifier.
For each admitted session, RampMeter tracks the longest prompt seen so far, whether a call is in flight, and when the last call ended.
A call is in flight from the time RampMeter forwards it to vLLM until the last output token returns, including time spent waiting inside vLLM.

As in Algorithm~\ref{alg:ramp-meter}, a session with a call in flight contributes its full estimated demand $v_s=m_s+\Delta(m_s)$ to $S$.
An idle session contributes $\hat P_k v_s$ in idle-time bin $k$ and zero beyond the last bin.
Every 0.5\,s, the replayer admits new sessions in arrival order while $S+v_{\mathrm{new}}\le C$.
The simulator applies the same rule inside the engine at each scheduling step, using the same profiling tables and capacity $C$.
In both implementations, subsequent calls bypass the admission queue.

\parhead{Replay setup.}
We run Qwen3-30B-A3B on one H200 with vLLM 0.31.0, a 60\,GiB GPU KV pool, and a 211.5\,GB host tier.
With eager offloading, vLLM copies each KV block to the host as it is computed.
The host tier therefore sets the admission budget $C$ at 2{,}151{,}488 tokens.

We replay Azure Copilot sessions using one random seed and the same initial KV tier occupancy in both systems.
The session order and start times match for all 532 sessions we checked.
New sessions arrive according to a Poisson process at 0.0194 sessions/s.
In the burst runs, this rate increases tenfold from minute 90 to minute 110.
The replayer sends prompts as token IDs and forces each output to its recorded length.
In our load sweep, all 14{,}467 completed calls match their recorded output lengths.

\parhead{Goodput and admission delays.}
We use the same scoring code for both systems and consider only TTFT, including any time spent in RampMeter's queue.
A call meets the SLO if its TTFT is at most 5$\times$ its unloaded TTFT, which we estimate from a separate calibration run on the H200.

Without a burst, goodput averages 0.444 calls/s on both systems over minutes 170--230, with SLO attainment near 98\%.
Under the baseline, both systems collapse within 10 minutes of the start of the burst.
In each system, goodput stays below 0.05 calls/s for 76 of the 80 minutes from minute 90 to minute 170.

RampMeter protects ongoing sessions by delaying new ones.
For sessions arriving during the burst, the median wait is 2{,}795\,s on the real server and 2{,}785\,s in the simulator.
Late in the run, however, more sessions remain in the admission queue on the real server than in the simulator.

\section{KV Pressure Model: Estimation and Validation}
\label{app:kv-pressure}

\parhead{Estimating KV growth.}
RampMeter estimates the KV demand of an admitted session $s$ as $v_s=m_s+\Delta(m_s)$, where $m_s$ is its longest prompt length so far and $\Delta(m_s)$ is the expected remaining growth.
For each call in the profiling data, let $m'$ be the longest prompt length observed in that session before the call and $M$ the maximum over the entire session.
We group calls by $m'$ into five bins (0--16K, 16--64K, 64--128K, 128--256K, and above 256K tokens) and average $M-m'$ within each bin to obtain $\Delta$.

To decide whether to admit a new session, RampMeter uses $v_{\mathrm{new}}$, the mean of $M$ across sessions.
Once the first call is admitted, its session contributes $v_s$ to $S$ while the call is in flight.

\parhead{Estimating return probabilities.}
RampMeter estimates the probability that an idle session will issue another call in the next $H=24$ hours.
We group idle ages into six bins starting at zero, with upper edges at 10\,s, 1\,min, 5\,min, 15\,min, 1\,h, and 24\,h.
For each bin $A_k=[a_{k-1},a_k)$, we measure the fraction of time in that bin for which the next call is at most $H$ away.

Let $g_i$ be the duration of idle period $i$ and $|\cdot|$ denote interval length.
The final idle period of each session has $g_i=\infty$ and contributes only to the denominator.
\[
\hat P_k =
\frac{\sum_{i:g_i<\infty} |A_k\cap[\max(0,g_i-H),g_i)|}
     {\sum_i |A_k\cap[0,g_i)|}.
\]
The estimated probability falls from 0.97 in the first bin to 0.05 in the last.
After 24 hours of inactivity, RampMeter assigns the session zero weight.
We build both the growth and return probability tables using trace days excluded from evaluation.

\begin{figure}[t]
\centering
\includegraphics[width=0.3\textwidth]{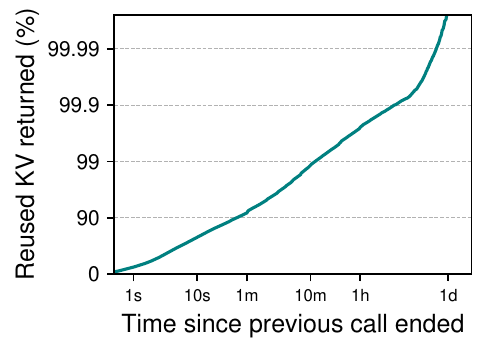}
\vspace{-0.15in}
\caption{Cumulative share of reused prefix tokens by gap between calls (FreeInference, all sessions). Each step up the vertical axis represents a tenfold decrease in the remaining share.}
\label{fig:reuse-gap}
\vspace{-0.1in}
\end{figure}

On FreeInference, 99\% of prefix reuse occurs within 12 minutes of the previous call's end, 99.9\% within 3.4 hours, and 99.99\% within 15.6 hours.
We measure the gap from the end of one call to the start of the next and weight it by the number of prefix tokens the next call reuses (Figure~\ref{fig:reuse-gap}).

\parhead{Expected demand at a steady load.}
In our model, the KV demand of idle sessions grows linearly with load, while the demand of busy sessions grows faster because calls take longer to complete.
For a fixed workload mix at steady load $0<\rho<1$, we approximate the mean demand as
\begin{equation}
E[S](\rho)\approx\kappa_{\mathrm{idle}}\,\rho+\kappa_{\mathrm{busy}}\,\frac{\rho}{1-\rho}.
\label{eq:es}
\end{equation}

By Little's law, the mean number of sessions in each state equals the session start rate $\lambda_s$ times the mean total time a session spends in that state.
We assume that $\lambda_s$ scales with $\rho$ and that the mean KV demand per session in each state is independent of load.

Tool and user delays in our replay are independent of server load.
If a session spends an average of $T_k$ in idle bin $k$, the weighted number of idle sessions is $\lambda_s\sum_k\hat P_k T_k$ on average.
Their contribution to $E[S]$ therefore scales with $\rho$.

For busy sessions, let $T_{\mathrm{busy}}$ be the mean total time a session spends waiting for its calls to complete at zero load.
Following the decode model in Section~\ref{sec:throughput-capacity}, we approximate this time under load by $T_{\mathrm{busy}}/(1-\rho)$.
The busy contribution thus scales with $\rho/(1-\rho)$.
Fitting Equation~\eqref{eq:es} to time-averaged demand in steady-state FreeInference runs gives $\kappa_{\mathrm{idle}}=5.46$M and $\kappa_{\mathrm{busy}}=1.33$M tokens.

RampMeter computes $S(t)$ directly from session state because the steady-state mean misses the effect of recent arrivals.
Within a run, weighting recent session starts by the idle-age kernel predicts idle demand with a correlation of 0.84--0.88.

\begin{algorithm}[t]
\caption{RampMeter on one replica}
\label{alg:ramp-meter}
\begin{algorithmic}[1]
\renewcommand{\algorithmicrequire}{\textbf{Input:}}
\renewcommand{\algorithmicensure}{\textbf{State:}}
\REQUIRE $\Delta(\ell)$: expected growth given longest prompt length $\ell$
\item[] \hspace{2.6em}$\hat P_k$: probability of a call in the next 24\,h for idle bin $k$
\item[] \hspace{2.6em}$v_{\mathrm{new}}$: mean of the maximum prompt lengths across sessions
\item[] \hspace{2.6em}$C$: effective KV pool capacity
\ENSURE $m_s$: longest prompt length so far for session $s$, initially 0
\item[] \hspace{2.6em}$v_s$: estimated KV demand of session $s$
\item[] \hspace{2.6em}$k_s$: idle-time bin of $s$ while it is idle
\item[] \hspace{2.6em}$B$: total demand of admitted sessions with a call in flight
\item[] \hspace{2.6em}$I_k$: unweighted demand of idle sessions in bin $k$
\STATE $B \gets 0$, $I_k \gets 0$ for $k=1,\dots,6$
\STATE initialize an empty FIFO queue for new sessions
\STATE \textbf{when} a call of session $s$ with prompt length $\ell$ arrives:
\STATE \hspace{1em} \textbf{if} $s$ is in bin $k_s$ \textbf{then} $I_{k_s} \gets I_{k_s} - v_s$
\STATE \hspace{1em} \textbf{else if} $s$ is admitted and busy \textbf{then} $B \gets B - v_s$
\STATE \hspace{1em} $m_s \gets \max(m_s, \ell)$
\STATE \hspace{1em} $v_s \gets m_s + \Delta(m_s)$
\STATE \hspace{1em} \textbf{if} $s$ is admitted \textbf{then} $B \gets B + v_s$
\STATE \hspace{1em} \textbf{else if} $s$ is not already queued \textbf{then} enqueue $s$
\STATE \textbf{when} the first call of session $s$ is admitted:
\STATE \hspace{1em} $B \gets B + v_s$
\STATE \textbf{when} the last in-flight call of session $s$ ends:
\STATE \hspace{1em} $B \gets B - v_s$
\STATE \hspace{1em} $k_s \gets 1$
\STATE \hspace{1em} $I_1 \gets I_1 + v_s$
\STATE \textbf{at} each scheduling step:
\STATE \hspace{1em} update $k_s$ and $I_k$ as idle sessions change bins
\STATE \hspace{1em} remove sessions past the last bin from the idle sums
\STATE \hspace{1em} $S \gets B + \sum_{k=1}^{6} \hat P_k I_k$
\STATE \hspace{1em} \textbf{if} the queue is nonempty and $S+v_{\mathrm{new}}\le C$ \textbf{then}
\STATE \hspace{2em} dequeue and admit the first session
\end{algorithmic}
\end{algorithm}

\parhead{Capacity threshold and early warning.}
The model flags a risk of collapse when $S(t)>C_{\mathrm{pool}}$, where $C_{\mathrm{pool}}$ is the effective KV capacity.
RampMeter also accounts for the incoming session and delays its first call if $S(t)+v_{\mathrm{new}}>C_{\mathrm{pool}}$.
Algorithm~\ref{alg:ramp-meter} denotes this capacity by $C$.
For the policies we evaluate, $C_{\mathrm{pool}}$ is the larger of the GPU and host KV capacities under eager tiering and their sum under lazy tiering.

\section{The Metastable Loop}\label{app:loop}
\begin{figure}[h]
\centering
\includegraphics[width=0.5\textwidth]{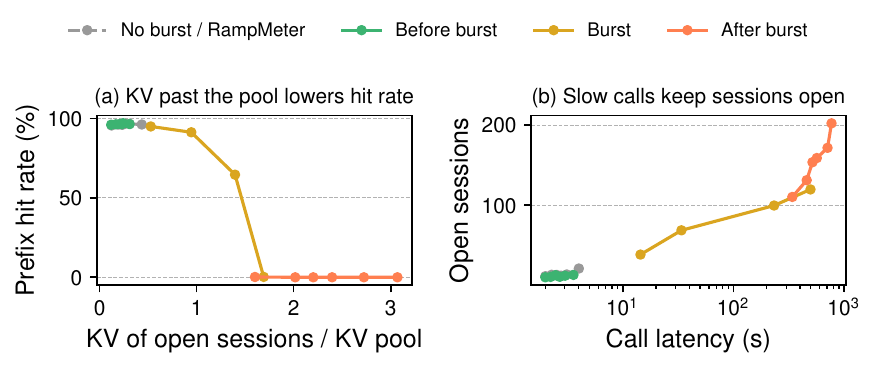}
\vspace{-0.25in}
\caption{Two links of the metastable loop (Azure Copilot, Llama-3.1-70B, one replica, burst runs without RampMeter; medians of 5-minute bins): (a) prefix hit rate versus the KV of open sessions as a share of the KV pool, and (b) open sessions versus call latency. Grey: runs without a burst and runs with RampMeter.}
\label{fig:metastable-loop-data}
\end{figure}

Figure~\ref{fig:metastable-loop-data} measures two links of the loop of Section~\ref{sec:agentic-metastability} in the Azure Copilot burst runs without RampMeter.
Once the KV of open sessions exceeds about 1.6 times the KV pool, the prefix hit rate falls to zero (Figure~\ref{fig:metastable-loop-data}(a)).
Calls then recompute their prefixes, and the median call latency rises from 2.6\,s before the burst to 540\,s.
Slower calls keep sessions open longer, so the median number of open sessions rises from 11 before the burst to 159 after it (Figure~\ref{fig:metastable-loop-data}(b)).
Runs without a burst and runs with RampMeter stay below half of the KV pool and keep calls fast.

\end{document}